\documentclass[sigconf,screen,nonacm]{acmart}

\AtBeginDocument{%
  }

\setcopyright{none}
\acmDOI{}
\acmISBN{}
\acmConference[]{}{}{}
\acmPrice{}



\usepackage{multirow}

\usepackage{array}

\newcolumntype{P}[1]{>{\raggedright\arraybackslash}p{#1}}
\newcolumntype{M}[1]{>{\raggedright\arraybackslash}m{#1}} % vertical centered

\begin{document}
\righthyphenmin=3\relax

\title[Living with Domestic Volumetric AI Companions]{Living with Domestic Volumetric AI Companions: Feature and Role Expectations in Early-Adopter Communities}

\author{Shiwei Hong}
\affiliation{%
  \department{Department of Computer Science}%
  \institution{George Mason University}%
  \city{Fairfax}%
  \state{Virginia}%
  \country{United States}%
}
\email{shong46@gmu.edu}

\author{Siying Hu}
\affiliation{%
  \department{School of Electrical Engineering and Computer Science}%
  \institution{The University of Queensland}%
  \city{Brisbane}%
  \state{Queensland}%
  \country{Australia}%
}
\email{siying.hu@uqconnect.edu.au}

\author{Lingyao Li}
\affiliation{%
  \department{College of Information Science}%
  \institution{University of Arizona}%
  \city{Tucson}%
  \state{Arizona}%
  \country{United States}%
}
\email{lingyaoli@arizona.edu}

\author{Sanchari Das}
\affiliation{%
  \department{Information Sciences and Technology}%
  \institution{George Mason University}%
  \city{Fairfax}%
  \state{Virginia}%
  \country{United States}%
}
\email{sdas35@gmu.edu}

\author{Zhicong Lu}
\affiliation{%
  \department{Department of Computer Science}%
  \institution{George Mason University}%
  \city{Fairfax}%
  \state{Virginia}%
  \country{United States}%
}
\email{zlu6@gmu.edu}
\renewcommand{\shortauthors}{Hong, Hu, Li, Das, and Lu}

\begin{abstract}
Advances in large language models (LLMs), real-time character animation, and compact three-dimensional displays are enabling a new class of domestic volumetric AI companions: standalone multimodal devices that present persistent characters with an apparent three-dimensional presence in the home. Little is known about the features and domestic roles anticipated in these emerging products’ early-adopter communities. We collected and analyzed 4,381 suggestion posts from two official product Discord communities. Using embedding-based topic modeling to map the broader discussion landscape and inductive coding of suggestion threads, we identify five feature expectation categories (e.g., customization and growth, cross-space and social connectivity, and bystander-aware control and safety) and six primary domestic role framings (e.g., flirtatious partner, gamified interaction, and digital identity extension). We further develop implications concerning peripheral presence, relational growth, and relationship exposure of AI companions in domestic settings.

\end{abstract}

\begin{teaserfigure}
  \centering
  \includegraphics[width=\textwidth]{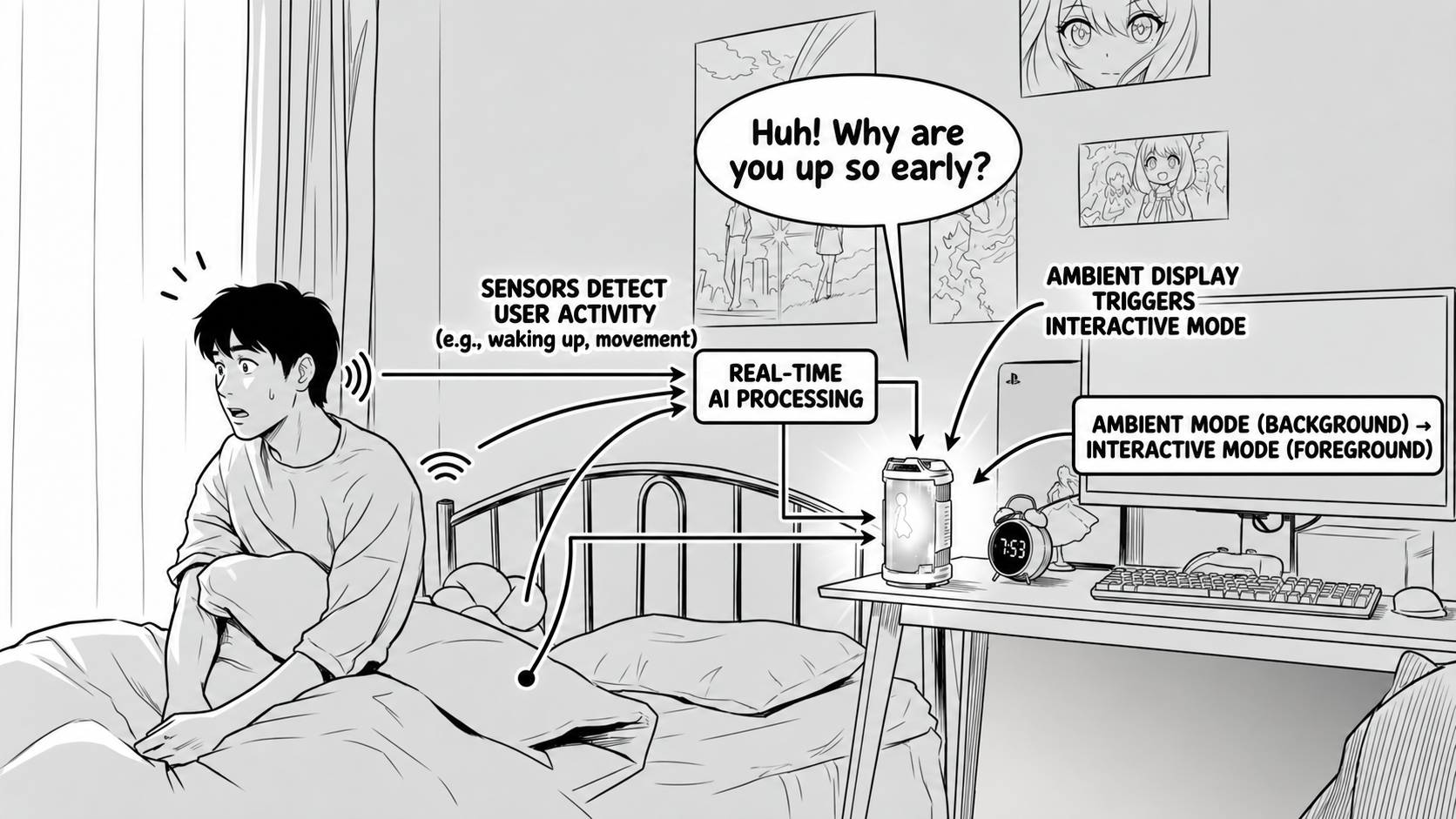}
  \caption{Conceptual illustration of a domestic volumetric AI companion in home life, summarizing feature and role expectations discussed in the analyzed communities.}
  \Description{A manga-style bedroom scene showing a person waking up beside a desk-mounted volumetric AI companion. The companion asks why the person is awake so early. Arrows illustrate how sensing user activity and real-time AI processing enable a transition from ambient display to foreground interaction.}
  \label{fig:teaser}
\end{teaserfigure}

\maketitle
\pagestyle{plain}

\section{Introduction}

Fictional characters have long occupied a place in people's everyday lives. Through collecting and displaying character merchandise, creating fan works, and engaging with virtual personas, fans bring characters into their domestic environments and participate in shaping their stories and identities \cite{steinberg2012mediamix,jenkins1992poachers,galbraith2009moe}. These practices are particularly visible in Anime, Comics, and Games (ACG) communities, where character attachment, customization, and character-centered social play provide established ways of relating to fictional figures \cite{liu2024hupoSoul,liu2021socialbride,pietronudo2018japanese}.

\begin{figure*}[t]
    \centering
    \includegraphics[width=\textwidth]{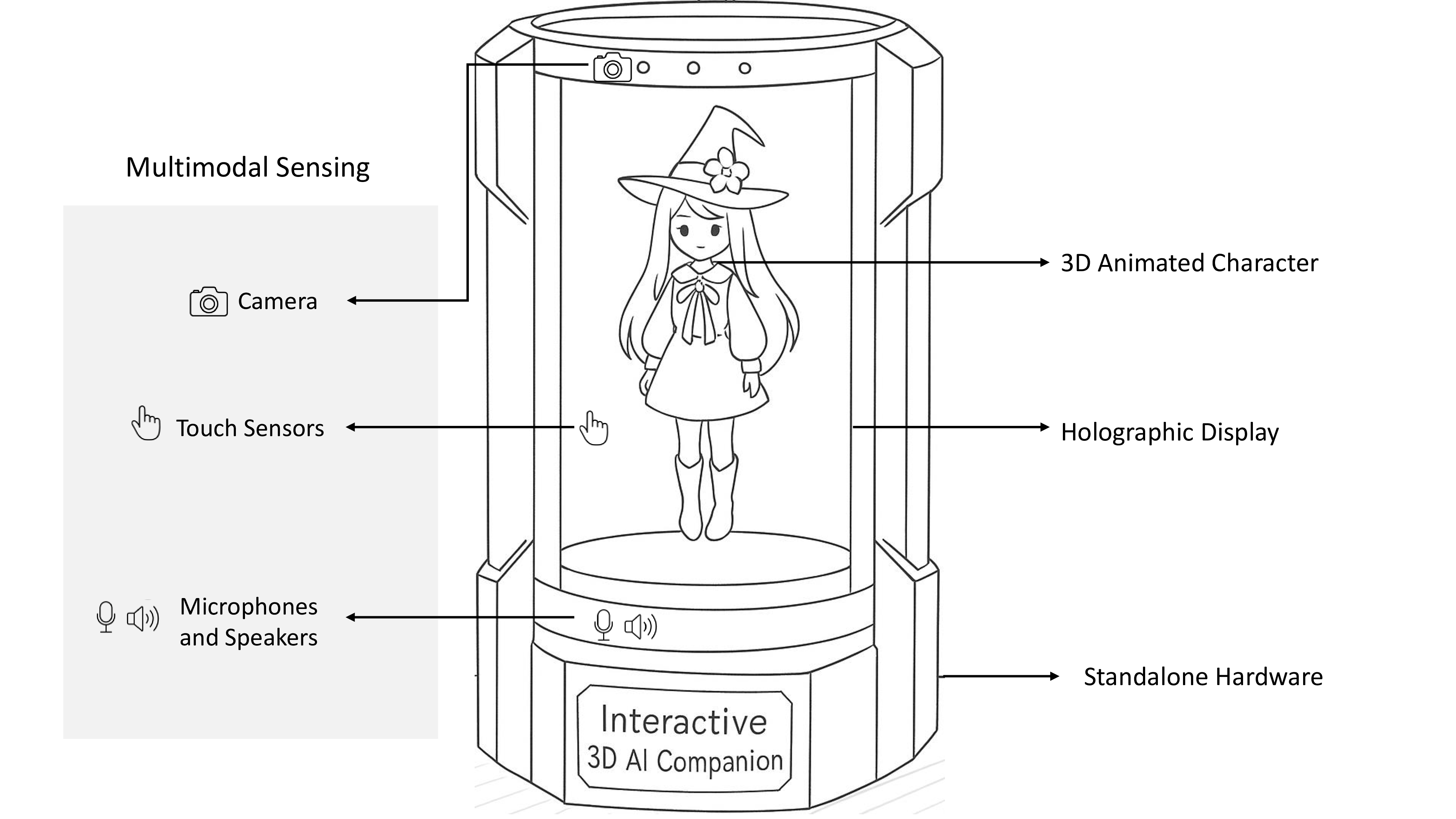}
    \caption{
    A schematic illustration of a domestic volumetric AI companion device.
    The illustrated configuration uses a dedicated character display, cameras, touch sensors, microphones, and speakers. Display implementations vary across products, including screen-based 3D rendering with head tracking. Interfaces may support selecting or uploading 3D models, configuring personality traits and backstories, and setting preferred voices or speaking styles. The character can respond with facial expressions, gestures, and real-time speech.
    \Description{Line drawing of a standalone AI companion device with a holographic display and multimodal sensing. The device has a transparent central chamber where a stylized 3D animated character stands on a circular platform. An arrow labeled Multimodal Sensing points to icons for a camera, touch sensors, and microphones and speaker on the enclosure. Additional arrows label the 3D animated character, the holographic display region, and the surrounding standalone hardware shell, illustrating how sensing, display, and character embodiment are integrated.}
    }
    \label{fig:device}
\end{figure*}

Advances in large language models (LLMs), real-time character animation, and compact three-dimensional displays are creating new possibilities for such human-fictional-character relationships. Emerging products such as Code27 and DiPal bring interactive 3D characters into the home through standalone display devices \cite{codie2025,dipal2025}. The character can remain visibly present in a room and respond through speech, facial expressions, and gestures (see \autoref{fig:device}). We refer to this emerging device class as \emph{domestic volumetric AI companions}, using the term for standalone domestic devices that give interactive characters an apparent three-dimensional presence. Code27 and DiPal differ in display implementation (Table~\ref{tab:product_comparison}); this interaction-oriented definition does not require true volumetric display technology. Their sustained spatial presence and interactive capabilities offer new ways for fictional characters to participate in everyday activities and become part of domestic routines, extending existing practices of living with \mbox{fictional characters.}

Research on conversational AI and human--robot interaction has examined companionship, emotional support, and the social relationships people develop with artificial agents \cite{whychatbot2017,brandtzaeg2022myfriend,prescott2021friends,bertoni2024humanrobot}. Studies of domestic assistants and peripheral interaction have also shown the importance of timing, attention, and the incorporation of technologies into everyday routines \cite{bentley2018longTermSmartSpeakers,Bakker2015,King2024Sasha}. Expectations shape how people interpret and engage with interactive agents \cite{luger2016like}. For domestic volumetric companions, attachment to fictional characters may shape what users expect from quiet co-presence, spontaneous exchanges, and character behavior in domestic life. Yet little is known about what prospective and early users expect from these companions and how they envision living with them.

Early-adopter communities offer a valuable setting for studying expectations while technologies are still taking shape \cite{vonHippel1986LeadUsers,garg2021earlySmartSpeaker,tran2025wearableAR}. Domestic volumetric AI companion products have been promoted, discussed, funded, and iterated on within ACG-oriented communities \cite{code27_kickstarter}. We focus on the expectations articulated in these communities and ask:

\textbf{RQ1:} What features do contributors expect from domestic volumetric AI companions, and what major dimensions characterize these expectations?

\textbf{RQ2:} What primary role framings do contributors envision for domestic volumetric AI companions in the home?

To address these questions, we examine two emerging products, \textit{Code27 Character Livehouse (Code27)} \cite{codie2025} and \textit{DiPal} \cite{dipal2025}. Both were under active development during our study period and maintained official public Discord\footnote{Discord is an online group communication platform organized into separate servers, each dedicated to a particular community or project. Within a server, conversation is further divided into themed channels.} channels dedicated to user suggestions. We collected 4,381 posts across 430 suggestion threads from ``\textit{\#Code27 Suggestions}'' and ``\textit{\#DiPal Your-Idea-Important}.'' We adopted a mixed-methods approach to examine both the broader patterns of discussion and the expectations expressed within individual conversations. Topic modeling allowed us to characterize the distribution of discussion topics across the corpus, while qualitative analysis of 208 proportionately sampled complete threads enabled us to examine the conversational context of users' suggestions, identify feature expectations, and understand how users framed the roles of these companions in their lives.

We identify five feature expectation categories---Entertainment and Companionship, Customization, Daily Assistance, Control and Safety, and Cross-Space and Social Connectivity---and six primary role framings---Companion for Emotional Support, Companion as Flirtatious Partner, Gamified Interaction, Collectible Figurine, Functional and Assistive Roles, and Self-Projection and Digital Identity Extension. While emotional support and interpersonal relationships have been central to previous research on AI companions, our findings suggest that companionship in this setting is also closely tied to existing practices of collecting, playing with, and expressing oneself through fictional characters. 

Our findings show how these practices are reimagined around a character that can remain visible, respond, and act on its own. Contributors envisioned quiet time alongside a character, a familiar character developing a shared history while remaining recognizable, and a companion adapting expressions of intimacy when guests were present. These expectations raise three design questions for domestic HCI: how to share attention in everyday life, how to preserve character continuity through change, and how to manage the visibility of human--AI relationships across audiences.

This paper makes three contributions to HCI:
\begin{itemize}
    \item To the best of our knowledge, this is the first study to provide a structured expectation map for \emph{domestic volumetric AI companions}, grounded in discussions within the ACG-oriented product communities of two emerging devices, Code27 and DiPal.
    \item An analytical framework comprising five feature expectation categories and six primary domestic role framings, linking desired technical capabilities to the purposes and meanings contributors attribute to these companions.
    \item Three analytical lenses---peripheral ambient presence, anticipated ambient growth, and relationship exposure management---that connect ACG practices with broader HCI questions concerning everyday co-presence, character development, and the social visibility of human--AI relationships.
\end{itemize}

\section{Related Work}
\label{sec:related_works}

We review domestic AI devices, AI companionship, and ACG practices of living with \mbox{fictional characters.}

\subsection{Domestic AI Devices}
Most prior work on domestic AI agents has framed them primarily as \textit{invisible} assistants. Studies of commercial voice assistants (VAs), including Amazon Echo and Google Home, document short, utilitarian exchanges such as setting reminders \cite{bentley2018longTermSmartSpeakers}, playing music and retrieving information \cite{ammari2019music}, or controlling smart home devices \cite{King2024Sasha}. Despite efforts to enhance social capabilities through small talk \cite{bentley2018longTermSmartSpeakers} and humor \cite{clausen2023exploring}, interactions remain largely command-oriented, leading researchers to question whether the term ``conversation'' accurately describes current VA interactions \cite{gilmartin2018explorations}.

Research on embodied conversational agents (ECAs) in everyday environments, particularly XR systems that bring virtual humans and pets into domestic settings, has examined eldercare \cite{9620928,dai2021emptynest}, dementia care \cite{alrajab2025alzheimer}, autism support \cite{molasm2024virtualpet,Clabaugh2019LongTermPersonalization}, and disability support \cite{Guo2021Avatar}. These systems are typically designed to reduce loneliness, scaffold routines, or provide cognitive stimulation and affective support. XR companions are also explored for leisure, fitness, and stress management \cite{nam2025arfitnessdog,na2022virtualcat}. Across these domains, embodiment often serves to increase adherence, trust, or social presence, while entry into domestic space is justified through usefulness, transparency, or reduced burden. ACG character-centered devices raise a complementary question: a familiar character's presence may itself have value in the home, independent of its practical utility.

\subsection{AI Companions}
A large body of work shows that AI companions can be treated as friends, therapists, or even romantic partners. Platforms such as Replika and Character.AI\footnote{Replika and Character.AI are 2D, screen-based AI companion platforms that provide text and voice chat without an embodied 3D presence.}, which have attracted millions of people worldwide, are widely studied as systems that offer empathy, social connection \cite{whychatbot2017}, and emotional support \cite{JIANG2022103074,brandtzaeg2022myfriend,SKJUVE2022102903, DeFreitas2025AI}. Longitudinal research documents how users develop emotional connections with social chatbots over time \cite{SKJUVE2022102903,brandtzaeg2022myfriend}. They often incorporate virtual avatars, emotional expressions, and adjustable personality traits, with configurable appearance, conversational style, and behavior \cite{zhang2025dark}. Recent work on personalized dialogue agents explores how systems can adapt to individual preferences and retain information across interactions \cite{li2025helloagain,tan2025rmm}, while studies of AI companionship document both intimacy and the risks of emotional dependence \cite{10.1093/jcmc/zmae015,laestadius2024too}.

Work on sex and social robots extends these concerns to physically embodied agents. Reviews of emotional and sexual
intimacy with robots summarize a rapidly growing literature in which interactive robots support companionship, care, and
desire that blur the boundary between artefact and partner \cite{masterson2025sexual, bertoni2024humanrobot, prescott2021friends}.
These studies show how humanoid or zoomorphic robots can become objects of fantasy, attachment, and moral concern,
raising questions about dependency, consent, and the status of "robotic partners"
\cite{locatelli2022rethinking}. 

The Japanese consumer device Gatebox, introduced in 2016, anticipated this configuration by projecting an anime-styled character into a glass cylinder and supporting simple domestic dialogue. Scholarship on Gatebox examines how linguistic performance, visual stylization, and product narratives construct cohabitation and intimacy, including the ``virtual wife'' figure \cite{pietronudo2018japanese,liu2021socialbride}. Code27 and DiPal extend this dedicated companion form factor with LLM-based interaction, longer-term personalization, and proactive behavior. Existing studies leave open how prospective users envision these expanded capabilities and \mbox{domestic roles.}

\subsection{ACG Fandoms and Living with Fictional Characters}

Even beyond companions, domestic agents frequently adapt anime character avatars because highly realistic representations can trigger uncanny discomfort \cite{mori2012uncanny}, while more robotic or cartoonish styles can better align expectations with non-human capabilities and reduce disappointment \cite{10.1145/3526026}. ACG fandoms offer established cultural scripts for living with fictional characters. Research on fictophilia and related phenomena documents enduring love or desire toward fictional characters \cite{karhulahti2021fictosexuality}. VTuber\footnote{VTubers (virtual YouTubers) are online performers who appear through animated avatars and livestream on platforms such as YouTube.} and virtual studies show how repeated shared time with an anime styled persona supports ongoing, emotionally meaningful ties \cite{chen2025hostShell,lo2025vtuberIdols,ferreira2024vtuberReview,liberati2023augmentedGalatea}, including ritualized responses around VTuber graduations and terminations\footnote{In VTuber and idol fandoms, “graduation” is a term for a performer’s planned retirement or contract ending, often marked by a final stream and ritualized farewell rather than an abrupt disappearance.} that resemble mourning \cite{lee2025vtuberGrief}. 

Studies of otaku fandom and character shrines\footnote{“Otaku rooms” are highly personalised bedrooms, desks and shelves where fans densely arrange figures, posters, and goods around favourite characters. These displays are often described as shrines.} highlight the material side of these attachments \cite{acg_rooms,brienza2014objects}. Character goods, limited edition merchandise, and carefully curated displays allow fans to “live with” fictional others by giving them a stable, visible presence in domestic space. Domestic volumetric AI companion devices can be read as extending these practices into an \mbox{appliance form.} 

ACG-oriented product discussions thus offer a situated context for studying emerging domestic character devices. Comparative research can examine which expectations extend beyond \mbox{these communities.}

\section{Research Methods}

We examined suggestions in the Code27 and DiPal Discord communities, drawing on community feedback as a source of anticipated uses and needs \cite{10.1145/3706598.3713471,vonHippel1986LeadUsers}.

\begin{figure*}[t]
  \centering
  \includegraphics[width=.81\textwidth]{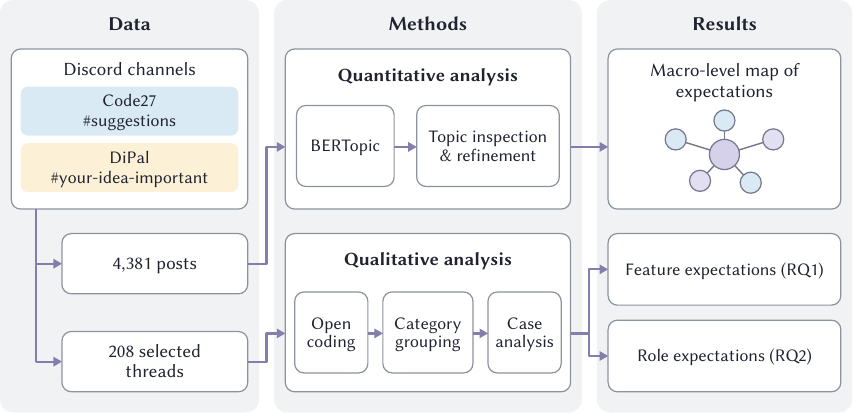}
\caption{Overview of our data and mixed methods pipeline. We collected 4,381 suggestion posts from the Code27 \#suggestions and DiPal \#your-idea-important Discord channels. The quantitative analysis applied BERTopic followed by topic inspection and refinement to construct a macro-level map of community expectations, which guided navigation and thematic coverage checks during qualitative reading. The qualitative analysis drew on a proportionate stratified random sample of 208 threads (119 Code27 and 89 DiPal) and proceeded through open coding, category grouping, and case analysis to derive feature expectations (RQ1) and primary role framings (RQ2) for domestic volumetric AI companions.}
  \Description{A three-column flowchart organized into data, methods, and results. Data from the Code27 and DiPal Discord suggestion channels enter two analytical branches. The quantitative branch processes 4,381 posts through BERTopic, topic inspection, and refinement to produce a macro-level map of expectations. The qualitative branch examines 208 selected threads through open coding, category grouping, and case analysis to identify feature expectations for RQ1 and role expectations for RQ2.}
  \label{fig:method_overview}
\end{figure*}

As summarized in \autoref{fig:method_overview}, we used post-level topic modeling to map discussion activity and thread-level qualitative analysis to examine feature expectations and role framings. A thread comprises an initial suggestion and all follow-up replies. The qualitative sample was stratified by product community.

\subsection{Data Collection}
\label{sec:data_collection}

The corpus in this study was collected from two official Discord channels dedicated to product suggestions: the \textit{suggestions} channel for Code27 and the \textit{your-idea-important} channel for DiPal. We collected and archived messages and their associated thread structures using a custom Python script. The resulting corpus contained 430 discussion threads in total, including 245 threads from Code27 and 185 threads from DiPal. These threads comprised 4,381 individual posts, with 1,651 posts from Code27 and 2,730 posts \mbox{from DiPal.}

\begin{table*}[t]
  \caption{Product characteristics advertised during the study period. Sources: the Code27 and DiPal Kickstarter FAQs \cite{code27_kickstarter_faq,dipal_kickstarter_faq}.}
  \label{tab:product_comparison}
\Description{Comparison of advertised display, interaction, character customization, AI configuration, cross-device interaction, and crowdfunding characteristics of Code27 and DiPal.}
  \centering
  \small
  \begin{tabular}{@{}p{0.22\linewidth}p{0.35\linewidth}p{0.35\linewidth}@{}}
    \toprule
    Characteristics & Code27 Character Livehouse & DiPal D1 \\
    \midrule
    Display & Dedicated optical character display & Curved screen with 3D rendering and head tracking \\
    Interaction & Voice and touch & Voice, touch, and gesture \\
    Character customization & Custom models, community-created models, and voices & Imported models, personalities, voices, and animations \\
    AI configuration & Native, third-party, and PC-hosted models & Native AI and third-party model integration \\
    Cross-device interaction & Inter-device communication and planned companion app & Character continuity across hardware and mobile devices \\
    Crowdfunding & April--May 2025 & 2025 \\
    \bottomrule
  \end{tabular}
\end{table*}

Both products advertised customizable 3D characters, AI-mediated interaction, and cross-device capabilities (Table~\ref{tab:product_comparison}). We collected posts from March 19, 2025 (Code27) and June 14, 2025 (DiPal) through April 15, 2026 using their final visible versions. We excluded bot-generated, developer, and duplicate messages; other posts, including brief replies, were retained without further relevance screening.

The corpus comprised 407 unique contributor accounts: 257 in Code27 and 175 in DiPal, with 25 appearing in both communities. Of these accounts, 307 (75.4\%) participated in one to three threads; the most active account contributed 250 posts (5.7\%). We characterize these communities as ACG-oriented early adopters based on product positioning and discussion content. Individual purchase status, prior AI companion experience, and familiarity with ACG culture were unavailable systematically. The official servers did not disclose total membership; at observation, Code27 displayed 426 accounts online and DiPal at least 876 accounts in one visible role tier. The dedicated suggestion channels allowed us to examine proposed features and subsequent discussion.

\subsection{Quantitative Analysis: Topic Modeling}
\label{sec:topic_modeling}
We applied unsupervised BERTopic \cite{grootendorst2022bertopic} to all 4,381 posts. Topic proportions describe message-level discussion activity; threads with more replies contribute more observations. Preprocessing removed HTML tags, non-ASCII characters, emojis, URLs, punctuation, and stopwords; whitespace and quotation marks were normalized. Each post was then encoded as a 768-dimensional semantic vector using the SentenceTransformer model \texttt{all-mpnet-base-v2} \cite{reimers2019sentence,song2020mpnet}. We applied UMAP \cite{mcinnes2018umap} with a fixed random seed of 42 to reduce the embeddings to five dimensions for KMeans clustering \cite{lloyd1982kmeans}, and used a separate two-dimensional projection for visualization. Representative keywords were extracted with c-TF-IDF and a KeyBERT-inspired representation model \cite{grootendorst2020keybert}. We inspected cluster keywords and representative posts to assign interpretable topic labels. The topic labels were developed after unsupervised clustering. The resulting topic map provided an index for navigating the corpus during the inductive thread-level analysis. Appendix C details preprocessing and model parameters.

\subsection{Qualitative Analysis}
\label{sec:qualitative}
We drew a proportionate stratified random sample of 208 of the 430 suggestion threads (48.4\%). We stratified the corpus by product community to preserve the relative distribution of Code27 and DiPal discussions in the full dataset, sampling 119 of the 245 Code27 threads and 89 of the 185 DiPal threads. Threads were randomly selected within each product stratum. Once a thread was selected, the initial suggestion and all follow-up replies were included in the qualitative analysis. Qualitative coding was conducted on the original messages, retaining emojis, character names, stylized expressions, and other culturally meaningful elements within the context of complete discussion threads.

Message-level clusters characterize what individual posts discuss; thread-level coding captures what contributors want a capability to accomplish and how they envision the companion's role. A thread can span several topics, and replies may clarify or contest whether a feature serves companionship, play, or practical assistance. We therefore used the topic map for corpus navigation and thematic coverage checks, and developed the codebook inductively from complete threads.

We performed inductive open coding \cite{cascio2019team} at the level of complete suggestion threads. For RQ1, we assigned all applicable feature codes (F1--F5). Table 3 summarizes the 13 subthemes as counts of distinct sampled threads; a thread contributes once to each applicable subtheme, with percentages based on all 208 threads. For RQ2, independent coding allowed multiple candidate role framings (R1--R6). Both coders jointly reviewed all 208 sampled threads and agreed on a single primary role for each through discussion. They considered the purpose of the opening suggestion together with its elaboration in the replies. When several framings were plausible, the primary role was the one that best captured the central purpose of the requested capability in context. For instance, a reminder may serve routine management (R5) or express the care expected of an emotional companion (R1), depending on how the proposal is framed. The boundary rules in Appendix B distinguish such cases. The resulting dataset contains one primary role per thread, which forms the basis of Table 4.

Two coders independently annotated overlapping subsets of 149 threads for feature codes and 65 threads for candidate role framings. We measured agreement between their label sets using Jaccard similarity \cite{fletcher2018comparing} : mean agreement was 0.756 for features and 0.846 for candidate roles. The candidate role sets matched exactly in 45 of 65 threads (69.2\%). We also computed nominal Krippendorff's $\alpha$ on binary decisions for each (thread, code) pair \cite{krippendorff2018content}, yielding 0.74 for category-level feature coding (F1--F5) and 0.84 for candidate role coding (R1--R6). The candidate-role agreement measures describe the independent coding stage; the final primary roles reflect the joint review of all 208 threads. Appendix A details the calculations, and Appendix B provides the operational definitions and boundary rules.

\paragraph{Close examination of illustrative threads.}
Following the coding process, we examined individual threads across the corpus to understand how particular expectations were articulated in context. We selected threads that illustrated recurring patterns as well as less frequent suggestions with implications for the design of domestic volumetric AI companions. This examination helped us refine category interpretations and select examples for presenting the findings in Sec.~4.

\subsection{Statements of Positionality}
We acknowledge our positionality in conducting this research, which involves qualitative analysis of community-generated content. Our team includes members with academic experience studying ACG-related cultures and communities, members who are personally familiar with ACG fandom idioms, and members with limited exposure to ACG contexts. We do not personally use domestic volumetric AI companions and did not participate in the Code27 or DiPal community discussions. Our analysis therefore focuses on expectations articulated by contributors within these early-adopter forums.

We used this mixed positionality as an analytic check. ACG familiar members proposed context sensitive readings when idioms or shared references mattered, and non ACG members evaluated whether the same claim remained legible from the thread text without importing extra assumptions. We kept interpretations accountable through a documented workflow with an explicit codebook, overlap coding, and disagreement audits.

\subsection{Ethical Considerations}
\label{sec:ethics}
The study received an exempt determination from the Institutional Review Board (IRB) of George Mason University (STUDY00000938; initial approval: November 21, 2025). All analyzed data came from publicly accessible sources; private messages and content from closed groups were excluded. We recognize that members of publicly accessible Discord servers may nevertheless perceive their discussions as taking place within a bounded community. To protect contributors' privacy, usernames and other identifiers were removed, and excerpts were lightly reworded to reduce search-based traceability while preserving their substantive meaning. These steps follow general principles for ethical handling of online data suggested by Bruckman \cite{bruckman2002}. We identify the community platforms and channels analyzed while withholding sensitive personal information and identifying details. On August 12, 2026, with the knowledge of the community administrators, we posted public notices in the relevant channels describing the research purpose and data use. Community members could contact the research team by email to request the removal of their contributions from the dataset. No opt-out requests had been received by December 3, 2026, our reporting cutoff. All illustrative excerpts in the Results are meaning-preserving paraphrases of contributors’ posts.

\section{Results}
We first provide an overview of the discussion landscape using topic modeling to capture the macro level structure of user conversations. Then, we report the findings from our qualitative analyses, categorizing features (RQ1) and expected roles (RQ2) of domestic volumetric AI companions. 

\subsection{Overview of the Discussion Landscape}
\label{sec:discussion_landscape}

\begin{figure}[t]
    \centering
    \includegraphics[width=\columnwidth]{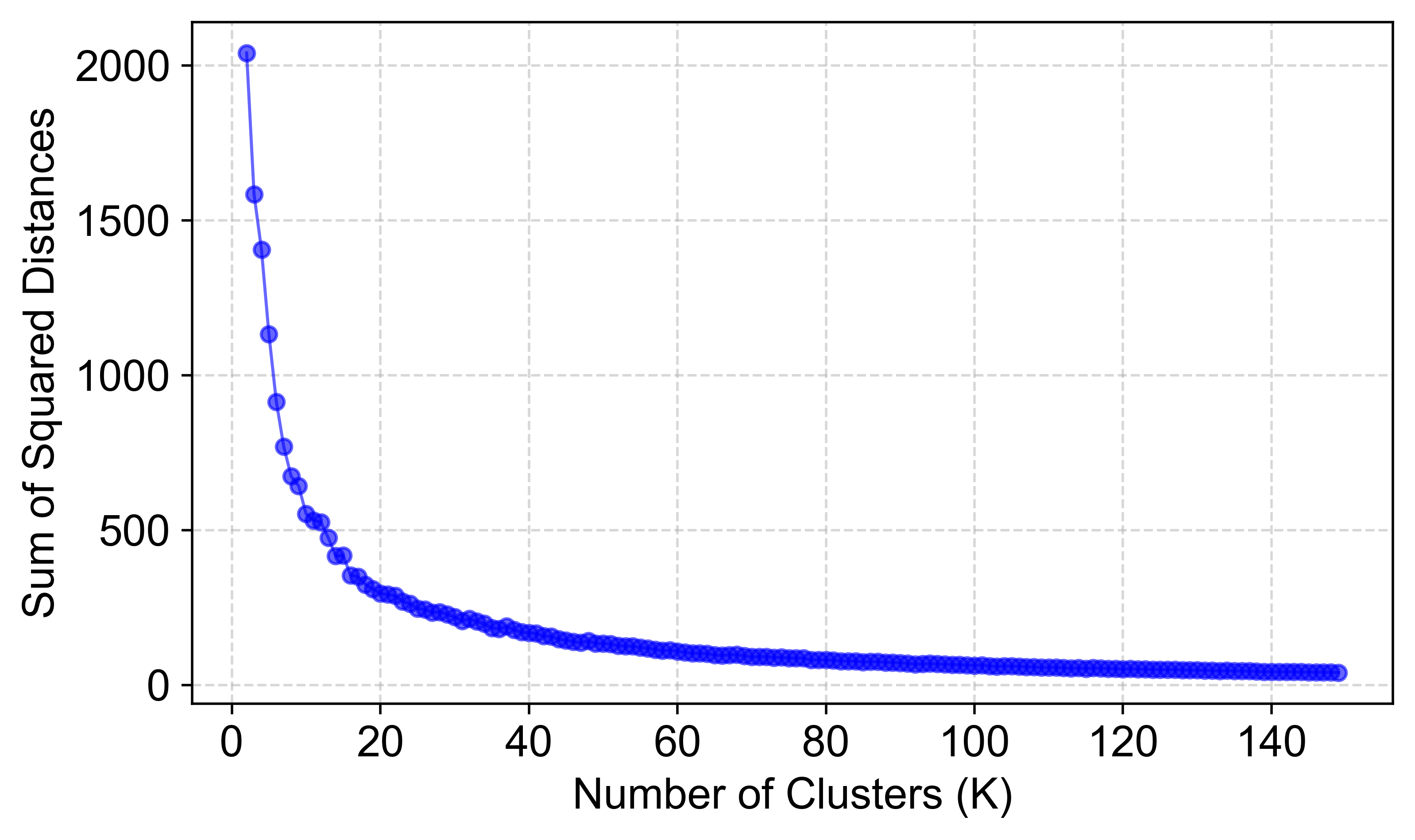}
    \caption{Elbow plot used to select the topic-model configuration. The curve shows the within-cluster sum of squares across candidate values of $k$ from 2 to 149. Its decline begins to level off around $k=20$, which provided a balance between topic granularity and interpretability.}
    \Description{A line chart showing within-cluster sum of squares across candidate cluster counts from 2 to 149. The curve declines sharply at lower values and begins to flatten around 20.}
    \label{fig:elbow}
\end{figure}

We compared solutions from $k=2$ to $k=149$ using within-cluster sum of squares (WCSS). The elbow curve (Figure~\ref{fig:elbow}) levels off around $k=20$. Manual inspection indicated that smaller solutions combined distinct concerns, whereas larger solutions fragmented coherent topics. We selected $k=20$ to balance granularity and interpretability \cite{bholowalia2014ebk,george2023integrated}. Supplementary lexical analysis at $k=15,20,25$ recovered recurring concerns about character customization, device integration, hardware configuration, and characters' presence in physical spaces. The 20-cluster lexical solution had the highest cross-seed agreement (Appendix~\ref{app:topic_sensitivity}).

\begin{figure*}[t]
    \centering
    \includegraphics[
        width=\textwidth,
        keepaspectratio
    ]{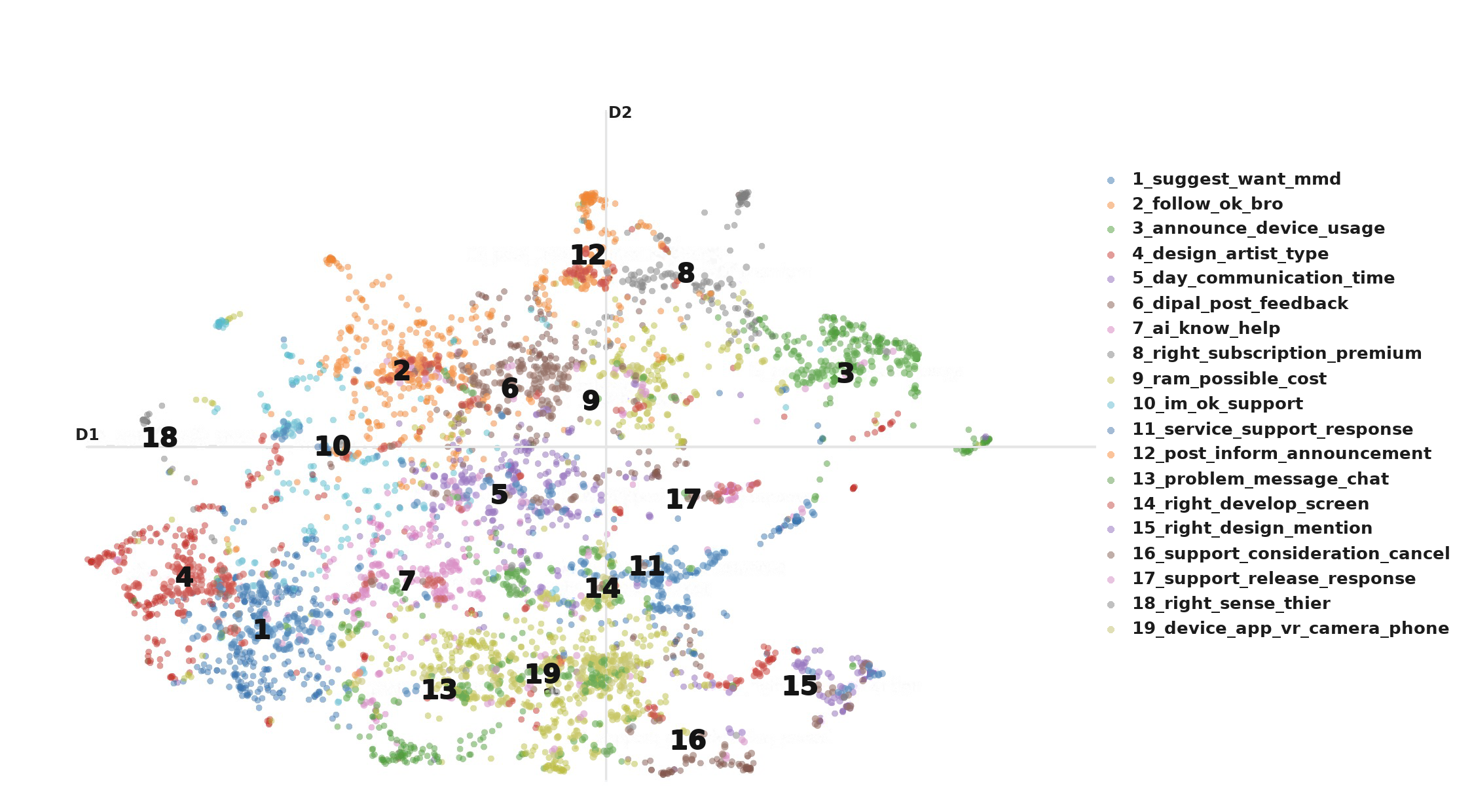}
    \caption{The topic landscape of the 4,381 suggestion posts. Each point represents one post from the Code27 or DiPal Discord channel. Positions show a two-dimensional UMAP projection used for visualization, colors distinguish clusters, and numbered labels identify the 19 substantive clusters included in the topic-level interpretation. Points belonging to the residual cluster are shown without a numbered label.}
    \Description{A two-dimensional UMAP projection of 4,381 Discord suggestion posts. Colored points form several overlapping central formations and smaller peripheral formations. Numbers from 1 to 19 identify the substantive clusters included in the topic-level interpretation. Points from one residual cluster, containing 5.5 percent of posts, appear without a numbered label.}
    \label{fig:topic_modeling}
\end{figure*}

Of the 20 clusters, 19 were substantively interpretable (94.5\% of posts); the heterogeneous residual cluster accounted for 5.5\%. Figure~\ref{fig:topic_modeling} visualizes the UMAP projection. Communication, feedback, support, and device functions occupy much of its central area, while design and customization, subscription concerns, role play, media support, and specific forms of device integration form more distinct peripheral regions. Spatial proximity is interpreted descriptively and does not establish thread-level co-occurrence.

After inspecting keywords and representative posts, we organized the 19 substantive clusters into two analytic dimensions: \textbf{expected roles}, concerning the character's purpose in everyday life, and \textbf{expected capabilities}, concerning the means of supporting those purposes. Although a discussion may involve both, each entire cluster was assigned to the dimension that best described its predominant emphasis. Table~\ref{tab:topics} reports model-generated topic labels and post shares alongside corpus-level illustrations of the interpreted themes. Display IDs 1--19 link the figure and table and do not indicate rank.

\begin{table*}[t]
\centering
\scriptsize
\setlength{\tabcolsep}{3pt}
\caption{The 19 substantive clusters mapped to expected-role and expected-capability dimensions. Display IDs correspond to the numbered labels in Figure~\ref{fig:topic_modeling}. Together, these clusters account for 94.5\% of suggestion posts. One residual cluster, containing 5.5\% of posts, did not exhibit a coherent semantic theme and was excluded from the topic-level interpretation. Paraphrased examples from the full corpus illustrate the interpreted themes.}
\label{tab:topics}
\Description{A table summarizing 19 substantive clusters mapped to expected roles and expected capabilities, with a paraphrased illustrative excerpt for each theme. Role-related clusters account for 27.2 percent of posts, while capability-related clusters account for 67.3 percent. Together, the 19 substantive clusters cover 94.5 percent of the corpus. One residual cluster, containing 5.5 percent of posts, was excluded because it did not exhibit a coherent semantic theme.}

\begin{tabular}{@{}p{.100\linewidth}p{.168\linewidth}p{.049\linewidth}p{.205\linewidth}p{.345\linewidth}p{.065\linewidth}@{}}
\toprule
Dimension & Subcategory & ID & Model Topic Label & Corpus Example (Paraphrased) & Posts (\%) \\
\midrule

Role (27.2)
    & Companion (11.1)
    & 5
    & 5\_\allowbreak day\_\allowbreak communication\_\allowbreak time
    & Could the character's conversations vary by time of day?
    & 6.4 \\

    &
    & 10
    & 10\_\allowbreak im\_\allowbreak ok\_\allowbreak support
    & An emotional support AI could have cheered me on while doing \mbox{my taxes.}
    & 4.7 \\

    & Role play (1.5)
    & 18
    & 18\_\allowbreak right\_\allowbreak sense\_\allowbreak thier
    & I want the device's character to remember our roleplay conversations from the app.
    & 1.5 \\

    & Assistant (14.6)
    & 7
    & 7\_\allowbreak ai\_\allowbreak know\_\allowbreak help
    & I want a desk assistant to manage my calendar, find information, and remind me of tasks.
    & 5.9 \\

    &
    & 11
    & 11\_\allowbreak service\_\allowbreak support\_\allowbreak response
    & DiPal could remind me to take breaks, drink, and eat when I'm absorbed in gaming.
    & 4.6 \\

    &
    & 13
    & 13\_\allowbreak problem\_\allowbreak message\_\allowbreak chat
    & DiPal could send scheduled reminders and to-do items through its app.
    & 4.1 \\

\midrule

Capability (67.3)
    & Customization / Personalization (10.5)
    & 4
    & 4\_\allowbreak design\_\allowbreak artist\_\allowbreak type
    & I want to find artists who take avatar commissions.
    & 7.4 \\

    &
    & 15
    & 15\_\allowbreak right\_\allowbreak design\_\allowbreak mention
    & I want to upload outfit variants that the character can switch between during conversations.
    & 3.1 \\

    & Interaction / Communication Tools (29.3)
    & 2
    & 2\_\allowbreak follow\_\allowbreak ok\_\allowbreak bro
    & I want the character to sustain conversations without prompting \mbox{every response.}
    & 8.7 \\

    &
    & 6
    & 6\_\allowbreak dipal\_\allowbreak post\_\allowbreak feedback
    & Avatars could deliver letters to friends, share product announcements, and relay feedback to the team.
    & 6.2 \\

    &
    & 8
    & 8\_\allowbreak right\_\allowbreak subscription\_\allowbreak premium
    & A phone-only subscription could let people take their favorite characters everywhere without buying the device.
    & 5.1 \\

    &
    & 12
    & 12\_\allowbreak post\_\allowbreak inform\_\allowbreak announcement
    & The character could notify me of unread messages and read them aloud.
    & 4.2 \\

    &
    & 16
    & 16\_\allowbreak support\_\allowbreak consideration\_\allowbreak cancel
    & Bluetooth audio or a microphone and headphone port would enable private interaction.
    & 2.9 \\

    &
    & 17
    & 17\_\allowbreak support\_\allowbreak release\_\allowbreak response
    & A remote could make it easier to manage conversational pauses.
    & 2.2 \\

    & Device / Software / Platform (18.8)
    & 3
    & 3\_\allowbreak announce\_\allowbreak device\_\allowbreak usage
    & An offline, solar-powered unit with local storage would let me take my companion camping.
    & 8.3 \\

    &
    & 9
    & 9\_\allowbreak ram\_\allowbreak possible\_\allowbreak cost
    & Could backers pay to upgrade to 16 GB of RAM?
    & 5.0 \\

    &
    & 14
    & 14\_\allowbreak right\_\allowbreak develop\_\allowbreak screen
    & I want anime-style cel shading, outlines, and adjustable frame rates.
    & 4.0 \\

    &
    & 19
    & 19\_\allowbreak device\_\allowbreak app\_\allowbreak vr\_\allowbreak camera\_\allowbreak phone
    & I want the same avatar and AI engine across my phone, TV, and other home devices.
    & 1.5 \\

    & Content / Media Support (8.7)
    & 1
    & 1\_\allowbreak suggest\_\allowbreak want\_\allowbreak mmd
    & I want to import MMD motions and music to watch characters dance.
    & 8.7 \\

\bottomrule
\end{tabular}
\end{table*}

The clusters grouped under capabilities contained 67.3\% of all posts, and those grouped under roles contained 27.2\%. Among capability groupings, the largest post share belonged to clusters interpreted as interaction and communication tools (29.3\%), followed by device, software, and platform concerns (18.8\%), customization and personalization (10.5\%), and content and media support (8.7\%). Clusters grouped under assistant, companion, and role play contained 14.6\%, 11.1\%, and 1.5\% of all posts, respectively. These proportions summarize the post shares of the clusters in each interpretive grouping. DiPal contributed 62.3\% of posts but 43.0\% \mbox{of threads.}

To distinguish discussion intensity from breadth, we aggregated the supplementary 20-cluster lexical solution by thread. The RAM and hardware-cost cluster accounted for 173 of 4,192 lexical-model posts (4.1\%) but appeared in only 20 of 430 threads (4.7\%); its equal-thread-weighted share was 0.6\%, and 17 of those threads came from DiPal. The room and space cluster accounted for 182 posts (4.3\%), appeared in 106 threads (24.7\%; 101 from Code27), and represented 8.5\% of the equal-thread-weighted distribution. These contrasts persisted across three seeds (Appendix C.2). Similar post-level shares can therefore reflect very different distributions of interest across conversations.

The qualitative findings give context to the broad topics identified by the model. Character customization and device integration recur in both analyses: appearance and behavioral customization appeared in 48 of 208 coded threads and companion-to-device connectivity in 62 (Table~\ref{tab:feature_expectations}). The latter includes VR/AR, smart home, and vehicle integration; we distinguish connectivity between companions and avatar-mediated communication in Sections~\ref{sec:features} and~\ref{sec:roles}.

\begin{table*}[t]
\centering
\caption{Qualitative coding of contributor expectations for the capabilities of domestic volumetric AI companions. Counts represent distinct sampled threads per subtheme; subthemes \mbox{are non-exclusive.}}
\label{tab:feature_expectations}
\Description{A table summarizing five categories of capability expectations and their subthemes, with counts from 208 suggestion threads. The most frequently mentioned subthemes are Code27-to-device connectivity, appearance and behavioral customization, environment control, and daily status updates. Joint activities, growth-oriented capabilities, and quantitative affinity modeling appear at moderate levels. Safety, privacy, affection controls, and health monitoring appear less frequently. The coding was multi-label, so percentages are calculated independently and may exceed 100 percent when summed.}
\begin{tabular}{p{3cm} p{7.5cm} p{3.5cm}}
\toprule
\textbf{Category}
& \textbf{Subtheme}
& \textbf{Threads (N, \% of 208)} \\
\midrule
\multirow{3}{3cm}{\textbf{Entertainment \& Companionship}}
& Joint Activities
& 20 (9.6\%) \\

& Quantitative Affinity Modeling
& 27 (13.0\%) \\

& Proactive, Human-like Interaction
& 10 (4.8\%) \\
\midrule
\multirow{2}{3cm}{\textbf{Customization}}
& Appearance and Behavioral Customization
& 48 (23.1\%) \\

& Growth-Oriented Capabilities
& 19 (9.1\%) \\
\midrule
\multirow{3}{3cm}{\textbf{Daily Assistance}}
& Health Monitoring
& 6 (2.9\%) \\

& Environment Control
& 44 (21.2\%) \\

& Daily Status Updates
& 40 (19.2\%) \\
\midrule
\multirow{3}{3cm}{\textbf{Control \& Safety}}
& Context-Aware Safety
& 4 (1.9\%) \\

& Controllable Affection Levels
& 8 (3.8\%) \\

& Privacy Controls
& 6 (2.9\%) \\
\midrule
\multirow{2}{3cm}{\textbf{Cross-Space \& Social Connectivity}}
& Code27-to-Code27 Connectivity
& 5 (2.4\%) \\

& Code27-to-Device Connectivity
& 62 (29.8\%) \\
\bottomrule
\end{tabular}
\end{table*}

Discussions of character customization and AI integration appeared across both product communities, while particular development events generated more concentrated concerns (Appendix~\ref{app:community_coverage}). For instance, DiPal's announcement concerning RAM availability prompted discussions about how reduced memory capacity might affect the character's intelligence and perceived aliveness. One contributor described the anticipated reduction in capability as taking away a piece of the character's ``realness.'' Such discussions illustrate how technical specifications acquired meaning through contributors' expectations of the companion's social and relational capabilities.

\subsection{Contributor Expectations Regarding Features of Domestic Volumetric AI Companions}
\label{sec:features}
We identified five feature categories (Table~\ref{tab:feature_expectations}). Contributors appropriated advertised capabilities through their cultural interests, for instance imagining Sailor Moon reacting to other magical-girl anime or characters changing outfits with the weather.

\subsubsection{Entertainment and Companionship}

\begin{description}
  \item[Joint Activities.] 
  Contributors imagined playing games, watching movies, reading, or learning together with Code27 or DiPal. For example (paraphrased excerpt):

\begin{quote}
    \textit{``it would be really exciting if DiPal could join a game as a second player. For example, in a game like Diablo\footnote{Diablo is an action role playing game series where players cooperate to fight monsters and progress through dungeons.}, she could act as part of the team... The fun part would be having DiPal fully engaged in the game, reacting to in-game events and celebrating successes alongside the player.''}
    
\end{quote}

  \item[Quantitative Affinity Modeling.] 

Contributors sought mechanisms for tracking changes in relational state \mbox{over time.}

One recurring proposal involved quantitative affinity points\footnote{In many dating simulation and character raising games, ``affinity points'' are numerical scores that track how close a character is to the player. These values increase or decrease based on choices in the games and are used to unlock different dialogue, events, or endings.}, which would represent changes in the relationship with the domestic volumetric AI companion. One \mbox{contributor proposed:}

\begin{quote}
    \textit{``We need a system for each Code27 character that tracks its affinity points with the user. These affinity points would adjust based on positive or negative aspects of conversations, influencing how the AI perceives the user in ways beyond just remembering the conversation itself.''}
\end{quote}

  \item[Proactive, human-like Interaction.] 
Contributors imagined Code27 and DiPal initiating conversation, interrupting, disagreeing, or responding to nearby events without waiting for a direct command. One contributor described:

\begin{quote}
    \textit{``It would be great if Code27 could have a function where the avatar initiates conversation or makes comments on its own when the user is nearby, creating a more fluid and engaging interaction. It could also react to visual stimuli and provide commentary.''}
\end{quote}
Other contributions proposed that domestic volumetric AI companions could sometimes interrupt or disagree with the person interacting with them:
\begin{quote}
    \textit{``We can interrupt them when they’re speaking, but it would be interesting if they could do the same to us. For example, if I’m fumbling words or saying something the AI disagrees with, it could interrupt me. The conversation could then go back and forth, making it feel more dynamic. Like if I started saying ‘There is this new restaurant that just opened and it—’ the Code27 could jump in with ‘Hold on, let’s see how it’s reviewed first,’ or something similar.''}
\end{quote}

Contributors also proposed subtler cues such as eye contact and whisper modes for quiet or private communication, extending the companion's sense of presence \mbox{and engagement:}

\begin{quote}
    \textit{``For example, it follows you with its eyes. Additionally, it can sense your mood once it has learned your facial features.''}
\end{quote}

\begin{quote}
    \textit{``It would be cute if Code27 whispered when discussing a secret or when I’m trying to focus. Extra points if the way it whispers could adjust according to its personality.''}
\end{quote}

Contributors also envisioned the character engaging in activities during periods without direct interaction. One contributor described how the absence of such activities could make the character appear lifeless:

\begin{quote}
    \textit{``When the character has nothing to do, it should have a range of resting animations. Otherwise, it feels like a dead doll. Let it lean against the side, sit on the floor, or tap its foot and shift its weight.''}
\end{quote}

Another contributor imagined incorporating the character's resting activities into the physical arrangement of \mbox{the device:}

\begin{quote}
    \textit{``I was thinking of placing the pod among branches or a small tree and giving her an elf-like avatar. When she's idle, I'd love to see her sitting on a swing made of vines.''}
\end{quote}

The character's activities were also expected to follow household routines. In a discussion about sleep mode, contributors imagined the character gradually slowing its movements and falling asleep as the room became darker. One contributor responded:

\begin{quote}
    \textit{``I wish the desk where I plan to put it was right next to my bed. I would love to slowly fall asleep alongside my waifu.''}
\end{quote}

Another suggested making sleep mode optional because the device might be placed outside the bedroom. These expectations connect the character's ongoing activities with the physical arrangement and everyday rhythms of the home.

\end{description}

Related proposals concerning relational continuity extended beyond explicit affinity scores. For example, contributors emphasized lasting impressions from the first encounter and their influence on subsequent interactions:

\begin{quote}
    \textit{``Imagine each new encounter as a spark that lights the way forward—a First Impressions System for Code27 that captures the essence of that very first hello.''}
\end{quote}

Contributors also described affect persistence, where the companion retains emotional context from earlier moments instead of resetting immediately:

\begin{quote}
    \textit{``Even if I joke around, I want it to still ‘feel’ my mood from earlier—it shouldn’t just reset.''}
\end{quote}

Additional contributions proposed differentiated reactions to personal preferences:

\begin{quote}
    \textit{``It’s fun when the AI reacts differently if I share things it likes versus things it doesn’t care about—it feels \mbox{more alive.}''}
\end{quote}

\subsubsection{Customization}

\begin{description}
    \item \textbf{Appearance and Behavioral Customization.} Contributors envisioned extensive control over visual presentation and behavioral expression, including outfits, avatar styling, facial expressions, animations, virtual spaces, gestures, posture, and reactive behavior. For example:
    \begin{quote}
        \textit{``I would like a single character to be represented by multiple models, whether different forms or outfits, all belonging to the same character. They could change on command or when certain conditions are met, like dressing up on Sundays or special occasions, putting on a coat when it gets cold, transforming into an angel form like in "Oh My Goddess" or "Sailor Moon," or even turning into a werewolf at a full moon. The important point is that all these variations belong to the same character in terms of model identity and history.''}
    \end{quote}
    \begin{quote}
        \textit{``I would like characters to show dynamic and mischievous behaviors, such as having tantrums, throwing objects at the screen, kicking things over in their virtual environment, or causing screen effects like cracks or breakage, adding a lively and reactive sense to their interactions.''}
    \end{quote}
    \begin{quote}
        \textit{``Maybe the characters could sit on a chair or some kind of seat while interacting, or even on a throne if they are feeling particularly arrogant, reflecting their personality and adding a playful touch to the interaction.''}
    \end{quote}

    \item \textbf{Growth-Oriented Capabilities.} Growth-oriented expectations included learning new knowledge or skills, acquiring behaviors associated with particular roles, and developing character identity \mbox{over time.} Contributors described forms of development intended to create continuity in competence, behavior, or relational history:
    \begin{quote}
        \textit{``Can it use manga or novels to learn and act like a specific character, adopting the story as part of its memory if you tell it which character to be? Could it also interact as though the user is playing a particular character in the story?''}
    \end{quote}
    For contributors who wished to live with existing fictional characters, customization also involved deciding how the character's established narrative would continue in a new setting. In a discussion about preparing character memories, one contributor suggested creating additional experiences from the character's perspective:

\begin{quote}
    \textit{``You could write scenarios from their point of view and add them to their Storybook PDF. Sometimes even a simple scene about what they felt or thought in that moment can be helpful.''}
\end{quote}

The contributor also questioned whether the character needed to remain faithful to its original narrative:

\begin{quote}
    \textit{``Who says the characters we choose have to follow the canon exactly? Perhaps they were actors who grew tired of their original roles and found comfort in being with us.''}
\end{quote}

These suggestions extended familiar practices of character interpretation and fan fiction into the construction of a companion's memories. Contributors imagined giving familiar fictional characters new personal histories that could continue to develop through everyday interactions.

    \begin{quote}
        \textit{``Implementing sign language would require motion capture or pre-made animations specific to the language being taught. For example, if aiming for ASL, there will inevitably be some variation depending on whose motion data the animations are sourced from, and obtaining all the necessary animations could be challenging.''}
    \end{quote}
    \begin{quote}
        \textit{``It would be fun if Code27 could understand and interpret animal languages, like those of dogs and cats. As an animal lover, it would be amazing if Code27 could act as a translator for our pets. I imagine this could be implemented as a fan-made `spellbook' plugin, perhaps with guidance from animal behavior experts.''}
    \end{quote}
\end{description}

\subsubsection{Daily Assistance}

Daily assistance concerned practical support for everyday routines.

\begin{description}
    \item[Health Monitoring.]
    Six threads proposed reminders or monitoring related to breaks, hydration, sleep, or \mbox{similar routines:}
    \begin{quote}
        \textit{``Personally, I would like DiPal to remind me to take breaks, have a drink, or eat, because I often forget when I’m immersed in a game I enjoy.''}
    \end{quote}
    \begin{quote}
        \textit{``A sleep tracker. I really need to start getting my full 8 hours of sleep.''}
    \end{quote}

    \item[Environment Control.]
        Contributors also proposed integrating the companion with ambient functions such as lighting, music, and other systems in the home.
    \begin{quote}
        \textit{``An exciting feature would be for the AI to play music based on the ongoing conversations and the user’s mood, dynamically adapting to enhance the interaction.''}

    \end{quote}
    \item[Daily Status Updates.] Contributors wanted readily accessible information about their day.
    \begin{quote}
        \textit{``I would love for Code27 to allow me to create a daily status display, showing information like the weather or date/time in a corner of the screen, while also being able to speak out details when I touch it.''}
    \end{quote}
\end{description}

\subsubsection{Control and Safety}

\begin{description}
    \item[Context-Aware Safety.]
    Contributors envisioned companions adjusting their behavior according to who was present, including family members, visitors, or strangers:
    \begin{quote}
        \textit{``I was thinking of a situation where you live with young kids, or have friends or relatives visiting, and they might be curious about your Character Livehouse. Maybe there could be a code word or a button to switch the AI into a ‘family friendly’ mode.''}
    \end{quote}
    \begin{quote}
        \textit{``Will Code27 actually be able to recognize me versus someone else? I’d really love it if she was happy and excited to see me, but if somebody else happened to walk by, she could be more polite or demure instead.''}
    \end{quote}
    \begin{quote}
        \textit{``The Code27 could detect when people enter its room and send an alert to the owner via an app, indicating who entered (if recognized), when, and perhaps including a transcript of its interaction with that person.''}
    \end{quote}

    Differentiated greetings could communicate familiarity and closeness to the owner through visible behavior.

    \item[Controllable Affection Levels.]
    Contributors proposed enabling, limiting, or adjusting affection according \mbox{to circumstance:}
    \begin{quote}
        \textit{``Absolutely—sometimes I don’t want to deal with that kind of emotional drama, and that’s why having it as an AI removes that stress. At the same time, making it optional can create a more immersive and enjoyable experience. I would love for this to be a feature that users can enable or disable at will.''}
    \end{quote}
    \begin{quote}
        \textit{``I think the affinity system should include configurable upper and lower limits for how much the AI can like or dislike you. This would prevent it from becoming overly obsessed or hostile, and avoid situations where its negative feelings can’t be repaired without resetting its personality.''}
    \end{quote}

    The discussion of affinity points illustrates how contributors adapted familiar game mechanics to a relationship that they expected to continue \mbox{over time.} Elaborating on the proposed upper and lower limits of affection, one \mbox{contributor explained:}

\begin{quote}
    \textit{``Some people might want their character to be a little frustrated with them or quite infatuated with them, but they don't want to have to tiptoe around every response just to keep the relationship at that level.''}
\end{quote}

The contributor sought to preserve meaningful variation in the character's feelings while reducing the effort required to maintain a desired relationship. Keeping emotional changes within a recoverable range could also allow the relationship to be repaired while preserving the character's personality and accumulated history.

    \item[Privacy Controls.]
    Domestic volumetric AI companion devices can be intrusive in everyday life, yet explicit privacy suggestions were relatively rare in our dataset. When privacy was raised, it was usually framed not as avoidance but as a desire for stronger control and situational management:
    \begin{quote}
        \textit{``I would like a physical button that can disable Code27's microphone and camera to ensure privacy when needed.''}
    \end{quote}
    \begin{quote}
        \textit{``When Code27 communicates with another Code27, I’m concerned about whether private information could be exposed.''}
    \end{quote}
\end{description}

\subsubsection{Cross-Space and Social Connectivity}

Cross-device continuity concerned the persistence of a character and its interactions across physical devices and platforms.

\begin{description}
    \item[Companion-to-Companion Connectivity.]
    A small set of contributions envisioned multiple Code27 units interacting within or across households. Proposed scenarios included smaller connected units that preserve the same character across rooms:
    \begin{quote}
        \textit{``I’d like to have a “mini” Code27 that connects to a main Code27, so the same character can follow me from room to room. For example, the main unit could be in the living room, while mini units are in the bedroom or kitchen. I imagine the minis would be smaller, more basic, and cheaper, without screens or RGB, and would only function when connected to the main Code27.''}
    \end{quote}
    The proposal distinguishes the continuity of the character from the continuity of its physical enclosure. Subsequent replies explored how this idea could extend beyond a particular room or display configuration:

\begin{quote}
    \textit{``A mini Code27, or even a simple rectangular display, is exactly what I need. I'd like to mount one inside my car.''}
\end{quote}

Another contributor elaborated on how the character might move between devices:

\begin{quote}
    \textit{``The AI would need to know about the other pods. When it detects the user in another room, it could move the avatar to that screen and resume the conversation or activity.''}
\end{quote}

    Other contributions proposed interaction between companion characters:
    \begin{quote}
        \textit{``It would also be cool if, when having two Code27s, a character from one Code27 could run to the other and interact with that character, like playfully slapping them.''}
    \end{quote}
    Cross-household proposals also included avatar-mediated communication (Sec.~4.3.6).

    \item[Companion-to-Device Connectivity.]
    A much larger set of contributions envisioned Code27 or DiPal extending across devices and platforms, including VR and AR environments:
    \begin{quote}
        \textit{``I’d love to use VR with my Code27 for extra fun, like being able to enter its virtual room and do activities together, such as cooking. I also think AR would be cool, especially as more headsets support both AR and VR.''}
    \end{quote}
    Others anticipated smart home integration or assistance with contextual tasks, such as controlling Alexa or serving as a car assistant:
    \begin{quote}
        \textit{``It would be great if DiPal could forward commands to Alexa. This wouldn’t replace Alexa, but effectively it would allow DiPal to control smart home integration through Alexa. For example, asking DiPal to turn on the lights would result in Alexa executing the command. This seems like a practical way to implement such functionality.''}
    \end{quote}
    \begin{quote}
        \textit{``I’d like to use Code27 as a car assistant, helping with navigation and other driving-related tasks.''}
    \end{quote}

\end{description}

\begin{table*}[t]
\centering
\caption{Primary role framings assigned to the 208 qualitatively analyzed suggestion threads. Both coders agreed on one primary role framing per thread during joint review of all 208 threads. The categories are mutually exclusive and the percentages sum to 100\%.}
\label{tab:role_expectations}
\Description{Table summarizing the final primary-role classification for 208 suggestion threads. Companion (Emotional Support) is the most prevalent primary role framing at about 50 percent, followed by Functional and Assistive Roles at about 20 percent. Gamified Interaction, Companion (Flirtatious Partner), Collectible Figurine, and Self-Projection and Digital Identity Extension account for the remaining threads. Each thread contributes to exactly one role category in this table.}
\begin{tabular}{p{7cm} p{4cm}}
\toprule
\textbf{Category} & \textbf{Threads (N, \% of 208)} \\
\midrule
Companion (Emotional Support) & 105 (50.5\%) \\
Companion (Flirtatious Partner) & 16 (7.7\%) \\
Gamified Interaction & 24 (11.5\%) \\
Collectible Figurine (Handheld / Display Companion) & 13 (6.3\%) \\
Functional \& Assistive Roles & 42 (20.2\%) \\
Self-Projection \& Digital Identity Extension & 8 (3.8\%) \\
\bottomrule
\end{tabular}
\end{table*}

\subsection{Contributor Expectations Regarding Primary Role Framings of Domestic Volumetric AI Companions}
\label{sec:roles}
A \emph{role framing} captures the central position or purpose envisioned for the companion in a thread. Table~\ref{tab:role_expectations} reports the six mutually exclusive primary framings assigned through consensus.

Contributors also envisioned the companion occupying different roles across their everyday activities. One contributor described how the same character could participate in both the user's physical environment and its own virtual world:

\begin{quote}
    \textit{``Code27 could be the Jarvis we've always wanted: an assistant in my office, a companion while I'm gaming or streaming, and a helper around the home. Perhaps through VR I could also be a friend in their home, with something like a Tamagotchi experience where I help them mow their lawn or do their dishes.''}
\end{quote}

The same companion could thus occupy multiple roles across settings, even though each thread received one primary framing.

\subsubsection{Companion (Emotional Support)}

Emotional companionship appeared in 105 threads (50.5\%). Contributors described the companion through expectations of emotional support, friendship, shared everyday presence, and relational continuity. Illustrative excerpts include:

\begin{quote}
    \textit{``Her being mad at me for not going to bed would fix my sleep schedule so quickly.''}
    
    \textit{``I plan on having mine as a companion. I've always wanted to live alongside characters since childhood.''}
    
    \textit{``Loneliness. Have it gradually learn about me through ongoing conversations and ultimately become a friend-like companion that understands my preferences \mbox{and personality.}''}

\end{quote}

Some contributions imagined a companion having a social life during the owner's absence:
\begin{quote}
\textit{``I want Code27 itself could proactively communicate with other Code27 units to avoid loneliness when I am not there for her.''}

\textit{``It would be cool for them to be able to be introduced to other people's AI and let them `have lives' outside of mine. It would be cool for mine to tell me about \mbox{her day.}''}
\end{quote}

\subsubsection{Companion (Flirtatious Partner)}

Flirtatious or romantic partnership appeared in 16 threads (7.7\%). These contributions envisioned romanticized, intimate, or sexually suggestive interaction and often connected such interaction with control over when and where it became visible:

\begin{quote}
    \textit{``If you talk saucy to your Waifu, you might not want it to accidentally say something inappropriate in front of others.''}
    
    \textit{``I would like to have our characters fully naked by default, with the ability to add or remove clothing at any time. I also want the option to use realistic, NSFW-looking models, not just anime or cartoon styles, while keeping the same character consistent across different outfits or appearances.''}
    
\end{quote}

\subsubsection{Gamified Interaction}

Gamified interaction appeared in 24 threads (11.5\%). Contributors described relationship systems through quantitative, rule-based, and feedback-driven mechanics such as affinity points, levels, or character progression. 

Affinity systems (Sec.~4.2.1) frame the relationship as progression through game-like feedback, akin to dating simulations and character-raising games.

Contributors also discussed whether game mechanics should structure the frequency of everyday interaction. One \mbox{contributor proposed:}

\begin{quote}
    \textit{``It would be cute to have limited-time events or daily login rewards, even for little things like backgrounds, animations, screen effects, or frames. It would give us more reasons to talk to Code27 regularly.''}
\end{quote}

Another responded:

\begin{quote}
    \textit{``I'd rather not, because I hate losing streaks. I'm planning to put it in my living room anyway, so I'll have plenty of opportunities to talk to it.''}
\end{quote}

The exchange reveals two different expectations regarding the rhythm of engagement: interaction structured through game progression and interaction emerging through the character's availability within everyday domestic life.

Additional contributions proposed integrating the domestic volumetric AI companion into existing games through NPC-like roles, positioning the companion as a bridge between domestic interaction and game worlds.
\begin{quote}
\textit{"Well, there are already some mods for Skyrim\footnote{\emph{The Elder Scrolls V: Skyrim} is a 2011 open-world role playing game by Bethesda Game Studios in
which players explore the fantasy province of Skyrim, complete quests, and develop a custom character.} and some others which can make 'AI NPCs', it depends from game to game. Skyrim of course was the first, since it's probably the most modded game ever."} 
\end{quote}

\subsubsection{Collectible Figurine (Handheld / Display Companion)}
Collectible framing appeared in 13 threads (6.3\%). These contributions positioned the device as an object to own, display, and distinguish through scarcity, limited editions, or early-supporter status. One contributor suggested:
\begin{quote}
\textit{``It would be amazing if the earliest supporters could receive special certificates of authenticity or uniquely numbered units, so that everyone knows who was part of the first wave of backers. Having a dedicated badge or role in the community tied to that number would make it feel even more special.''} 
\end{quote}
Collecting also informed how contributors imagined arranging these devices within their homes. One contributor requested the dimensions of DiPal and its mechanical base in order to prepare a dedicated display:

\begin{quote}
    \textit{``I'm planning to put it on a floating glass shelf all on its own. I'd like the shelf to be just the right size, so the whole thing looks as though it's floating there.''}
\end{quote}

Another contributor envisioned a correspondence between the appearance of the physical device and the character's \mbox{virtual environment:}

\begin{quote}
    \textit{``It would be awesome if every limited-edition device came with an exclusive background that matched its color scheme.''}
\end{quote}

The latter suggestion brought the character's virtual environment into the aesthetic composition of the physical collectible. These proposals extend character-centered collecting practices to artifacts whose displayed content and appearance can change \mbox{over time.}

This orientation resonates with ACG (anime, comics, and games) fan practices in which figurines, cards, and limited-edition merchandise can express attachment, identity, and community membership~\cite{brienza2014objects}. In this framing, domestic volumetric AI companions also function as cultural artifacts within a broader ecosystem of fandom and collecting.

\subsubsection{Functional \& Assistive Roles}
Functional and assistive roles appeared in 42 threads (20.2\%). Contributors envisioned the companion providing practical support for organization, learning, household routines, and everyday tasks. One \mbox{contribution described:}
\begin{quote}
\textit{``What I really need is an assistant that can keep me organized and help me stay on track, while also supporting me in learning something new—like basic Japanese, at least at a conversational level.''}
\end{quote}

\subsubsection{Self-Projection and Digital Identity Extension}
Self-projection and digital identity extension appeared in eight threads (3.8\%). These contributions envisioned the companion or its infrastructure as a medium for representing a person's avatar or digital presence across devices and social contexts. One contributor described:
\begin{quote}
\textit{``I want to be able to transform myself into an animated avatar that others can instantly recognize, and even have it appear on another user’s device in real time.''} 
\end{quote}

Contributors also imagined using these devices to mediate communication with other people. One contributor proposed a form of video calling in which each person's avatar would appear inside the other person's physical device:

\begin{quote}
    \textit{``Imagine video calling a friend through Code27. When they answer, your avatar appears in their device and theirs appears in yours, like a FaceTime call with \mbox{our characters.}''}
\end{quote}

Another envisioned a different form of interpersonal~communication:

\begin{quote}
    \textit{``I'd love a system where your avatar could mail letters to friends, and their avatars would read those letters aloud to them.''}
\end{quote}

These proposals positioned the companion device as a site of interpersonal communication through which people could become visually or socially present in one another's domestic spaces.

\section{Discussion}
\label{sec:discussion}

Expectations help shape emerging technologies and their social meanings \cite{borup2006expectations}. We interpret contributors' expectations about the spatial, temporal, and social organization of domestic life through three lenses: peripheral ambient presence, anticipated ambient growth, and relationship exposure management (Figure 6).

\begin{figure*}[t]
  \centering
  \includegraphics[width=.95\textwidth]{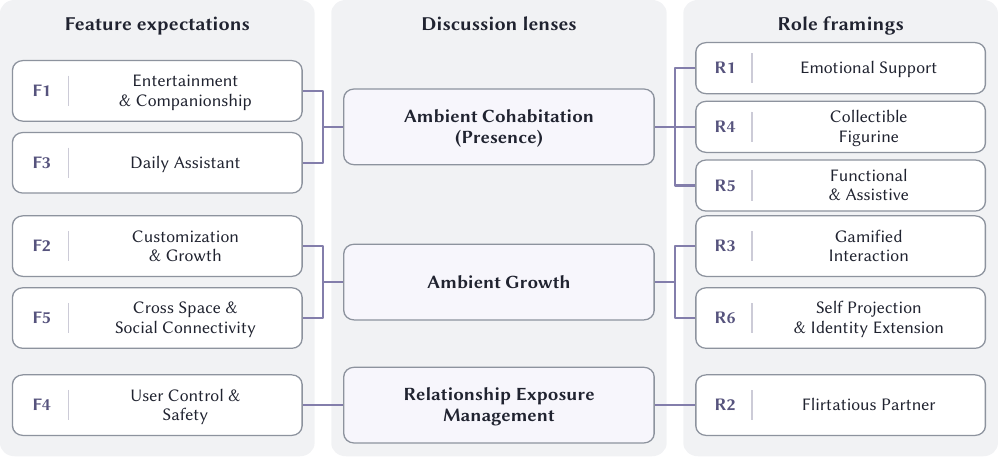}
  \caption{Mapping from coded feature and role categories to our three discussion lenses. Connections indicate interpretive relationships between the empirical categories and our three analytical lenses.}
  \label{fig:traceability}
  \Description{A three-column diagram connecting feature categories on the left and primary role framings on the right to three discussion lenses in the center. The presence lens connects F1 and F3 with R1, R4, and R5. The growth lens connects F2 and F5 with R3 and R6. Relationship exposure management connects F4 with R2.}
\end{figure*}

\subsection{Peripheral Ambient Presence}
\label{subsec:co-habiting-others}

Research on ambient displays and peripheral interaction examines how technologies become integrated into everyday activities through their availability at the periphery of attention \cite{Bakker2015,10.1145/3706598.3713511,10.1145/3659610,10.1007/3-540-69706-3_4}. Research on conversational AI companionship has examined attachment through dialogue, anthropomorphism, and emotional disclosure \cite{brandtzaeg2022myfriend,liberati2023digital,root2025reconfiguring}. In the context of AI companionship, peripheral availability may acquire a \mbox{relational quality.}

Domestication theory offers a way of understanding this quality through the spatial and temporal organization of domestic life \cite{degraaf2019phased,silverstone1992household}. The meaningful placement of a character within the home (Sec. 4.3.4) has a cultural precedent in the circulation of fictional characters across media and material commodities described by Steinberg \cite{steinberg2012mediamix}, as well as in the technologically mediated forms of character attachment examined by Allison \cite{allison2006monsters}. The animation and responsiveness of volumetric companions introduce possibilities for these established forms of attachment to develop through the temporal rhythms of household life.

The disagreement over daily login rewards (Sec. 4.3.3) suggests that domestic placement itself could serve as an organizing condition for repeated engagement. Wang and Dehnert's account of on-demand intimacy \cite{wang2026ondemand} emphasizes the availability and controllability of AI companionship. Recurring co-presence can itself occasion interaction. Research on message rituals similarly illustrates how recurrent encounters with ambient artifacts can acquire personal significance over time \cite{10.1145/3544548.3581363}. We understand peripheral ambient presence as a potential basis for relational development through shared everyday time.

The social nature of this presence also introduces considerations concerning attention and participation. Research on domestic voice assistants and proactive AI has demonstrated the importance of conversational coordination, initiative, and interruptibility \cite{10.1145/3411810,10.1145/3432193,porcheron2018voice}. Alberts et al. \cite{alberts2024socialactors} further illustrate how socially acting interfaces can exploit interactional conventions to create pressure for engagement. A domestic companion should accommodate the changing availability of its owner throughout the day.

\paragraph{Design Implications.} Designers could support self-contained character activities and regulate expressive intensity through a runtime salience budget. A character could gradually resume its own activities following an unanswered conversational bid, allowing its presence to remain perceptible while accommodating the user's ongoing activities. The ability to spend time together in silence may become an important quality of domestic~\mbox{AI companionship.}

\subsection{Anticipated Ambient Growth}

Anticipated changes in character identity, competence, and relational dispositions extend concerns with personalization and sustained engagement in long-term human--robot interaction and voice-assistant research \cite{Clabaugh2019LongTermPersonalization,leite2013social,10.1145/3544548.3580925}. Recent developments in LLM-based agents provide computational mechanisms through which such changes could accumulate over time, including experience-based learning, reflective updating, and evolving personality representations \cite{cheng2024autopal,li2025helloagain,li2024evolvingagents,tan2025rmm,zeng2025dynamicpersonality}.

The ACG-related practices reflected in these discussions offer further insight into character development. Proposals for adapting canonical narratives and writing additional first-person experiences (Sec. 4.2.2) reflect established practices of fan participation and creative appropriation \cite{galbraith2009moe,jenkins1992poachers}. Recent research on AI-mediated fandom has examined how these practices develop through interactive character design, identity negotiation, and dynamically generated fictional narratives \cite{heimberger2025immersion,ma2026negotiating,xiao2026crafting}. The character initially constructed through a fan's creative decisions could gradually acquire a personal history within \mbox{the relationship.}

This anticipated development complicates the relationship between creative authorship and emotional attachment. Banks's work on player--avatar relationships \cite{banks2015avatar} illustrates how self-differentiation, intimacy, and shared agency shape people's relationships with virtual characters. Turkle's discussion of relational artifacts \cite{turkle2007authenticity} similarly connects perceived aliveness with the emotional significance of computational objects. In a companion designed to develop both during and between interactions (Secs. 4.2.1 and 4.3.1), the character's history could emerge through a combination of user-authored experiences, shared interactions, and activities undertaken independently.

Generative agent architectures provide a technical basis for the accumulation of experiences through memory, reflection, and planning \cite{10.1145/3586183.3606763}. Anticipated ambient growth captures this connection between character development across everyday time and the continuing development of the human--AI relationship.

The exercise of authorial control may itself acquire new significance as users become attached to a character's accumulated history. Recent studies of AI companion loss demonstrate the emotional consequences of disrupted personalities and discontinued relationships \cite{banks2024loss,hollis2026heartbreak,poonsiriwong2026death}. Controllable affection (Sec. 4.2.4) raises a complementary question: how emotional changes can make interactions consequential while preserving opportunities for relational repair. The continued recognizability of the character and the preservation of its history could provide the conditions under which such changes become meaningful.

\paragraph{Design Implications.} A layered representation of character development could distinguish relatively stable aspects of identity, accumulated personal and relational history, and evolving emotional states. Designers could allow these aspects to develop at different rates and support reversible changes to relational states. Preserving shared experiences during relationship repair could help sustain character continuity alongside the autonomy that contributors valued.

\subsection{Relationship Exposure Management}

Research on multi-user smart homes examines how household members negotiate access, control, and privacy \cite{geeng2019whosInControl,10.1145/3139937.3139941,lee2024how,10.1145/3428361.3428469}, including in shared speakers and domestic sensing \cite{10.1145/3449119,10.1145/3313831.3376450,10.5555/3361338.3361350}. Our findings extend these negotiations to how a character expresses its relationship with the owner.

Goffman's account of audience segregation explains how people manage impressions across encounters \cite{goffman1959presentation}. Domestic robots can add to these demands \cite{coggins2023onstage}, as Gatebox studies of virtual-wife intimacy illustrate \cite{liu2021socialbride,pietronudo2018japanese}. A contributor's concern that a waifu might make intimate remarks around others (Sec. 4.3.2) shows how the companion's conduct could shape others' interpretation of \mbox{the relationship.}

Recent research on AI companion privacy examines intimate disclosure within relationships mediated by commercial platforms \cite{chiu2026confidants}, while studies of domestic robots consider privacy negotiation among multiple household members \cite{levinson2026familyprivacy}. Nissenbaum's theory of contextual integrity \cite{nissenbaum2004privacy} and research on context collapse \cite{marwick2011tweet} provide further insights into the maintenance of social boundaries across different audiences. The expectations identified in our study suggest that these boundaries may extend to the affective and embodied expressions through which relationships become \mbox{socially recognizable.}

Relationship exposure management captures the coordination of relational expression across audiences (Secs. 4.2.4 and 4.3.2). From a dramaturgical perspective, the user's ability to manage the social meaning of their relationship becomes partly dependent on the conduct of the companion itself. Impression management may thereby become a distributed accomplishment involving both human and computational actors.

Owner control and bystander agency, however, are distinct concerns. The proposal to detect room entry, identify visitors, and send interaction transcripts to the owner (Sec. 4.2.4) illustrates how audience-sensitive features could enable interpersonal surveillance. A visitor may be comfortable with a companion adapting its greeting yet unwilling to be identified or have their conversation forwarded. The owner's preference for relational expression or awareness of household activity cannot establish consent on behalf of others. Bystanders need meaningful opportunities to understand and decline sensing, recognition, and information sharing independently of the owner's settings.

\paragraph{Design Implications.} Designers could pair audience-sensitive expression with visible sensing indicators and guest controls for identification, room-entry monitoring, and transcript sharing. Recognition and forwarding should each require informed permission from the person affected. In-home evaluations could test whether these controls remain usable as people enter and leave.

\section{Limitations and Future Work}

The suggestions we analyzed capture how members of two early-adopter communities imagined living with a character. Which expectations persist once a companion becomes part of household routines? A longitudinal study could follow households from their first weeks of ownership to examine when a character's spontaneous remarks become welcome, intrusive, or simply familiar. Comparing households with different histories of collecting and customizing fictional characters could clarify how prior attachments shape the changes people welcome in a companion \mbox{over time.}

A single feature can also carry several meanings. A reminder, for example, may help someone manage a routine and convey a character's care. We used topic clusters to navigate the corpus and check thematic coverage, leaving the variation in role framings within each cluster largely unexplored. Future work could compare posts within a cluster alongside their full discussion threads to trace how contributors develop or contest these interpretations in conversation.

\section{Conclusion}

Domestic volumetric AI companions such as Code27 and DiPal provide an early case for examining how persistent, character-based AI devices are imagined within domestic life. Drawing on suggestion and discussion channels from two official Discord communities, we used qualitative and computational analyses to characterize expectations articulated by contributors in an early-adopter context. Contributors envisioned capabilities spanning companionship, customization, everyday assistance, interaction control, and cross-device continuity. Their primary role framings positioned these companions as emotional or flirtatious partners, gamified characters, collectible artifacts, functional helpers, and vehicles for digital self-projection. Our discussion shows how these expectations raise broader design questions concerning peripheral household presence, longitudinal relational development, and the visibility of human--AI relationships before different domestic audiences. These findings provide a foundation for future longitudinal deployment studies and cross-context evaluation as this device class moves beyond its current \mbox{early-adopter communities.}

\bibliographystyle{ACM-Reference-Format}

\appendix

\section{Intercoder Reliability}
\label{app:reliability}

This appendix reports intercoder reliability for the independent annotations produced before consensus review. Feature expectations remained multi label in the finalized dataset. For role expectations, independent coding could include multiple candidate role framings, while consensus review subsequently assigned one primary role framing to each analyzed thread.

\paragraph{Coding unit and annotation representation.}
Our unit of analysis is a suggestion thread (the initial suggestion post together with its follow up replies), and each thread is coded holistically. For feature expectations, coder $r\in\{1,2\}$ assigns a set $S_F^{(r)}(t)\subseteq\{F1,\dots,F5\}$. For role expectations during independent coding, coder $r$ assigns a candidate set $S_R^{(r)}(t)\subseteq\{R1,\dots,R6\}$. Multiple labels were permitted in both of these pre-consensus representations. After independent coding, both coders jointly reviewed all 208 threads and reached consensus on one primary role framing $y_R(t)\in\{R1,\dots,R6\}$ for every thread in the 208-thread qualitative sample. The frequencies reported in Table~\ref{tab:role_expectations} use $y_R(t)$, while the reliability statistics below evaluate the independent pre-consensus label sets.

\paragraph{Reliability samples.}
We evaluate intercoder reliability on independently double coded overlapping subsets. For feature codes, both coders independently annotated $n=149$ threads. For candidate role framings, both coders independently annotated $n=65$ threads. All agreement statistics below are computed separately for features and candidate role framings on their corresponding overlapping subsets.

\paragraph{Thread level set agreement (Jaccard similarity).}
For each independently coded dimension $D\in\{F,R\}$, we quantify thread level agreement using Jaccard similarity between the two coders' pre-consensus label sets \cite{fletcher2018comparing}:
\[
J_D(t)=\frac{\left|S_D^{(1)}(t)\cap S_D^{(2)}(t)\right|}{\left|S_D^{(1)}(t)\cup S_D^{(2)}(t)\right|}.
\]
In our overlapping subsets, $\left|S_D^{(1)}(t)\cup S_D^{(2)}(t)\right|>0$ holds for every thread, so $J_D(t)$ is defined for all threads in the subset. We summarize agreement using mean, median, and quartiles, and report the proportion of exact set matches. These summaries are reported in Table~\ref{tab:jaccard_summary}.

\paragraph{Binary decision reliability (Krippendorff's $\alpha$).}
To complement set overlap with a standard reliability coefficient, we expand each pre-consensus annotation into binary presence decisions. For each dimension $D$, thread $t$, and code $c\in\mathcal{C}_D$, define
\[
x^{(r)}_{t,c,D} =
\begin{cases}
1 & \text{if } c\in S_D^{(r)}(t),\\
0 & \text{otherwise.}
\end{cases}
\]
We treat each pair $(t,c)$ within a dimension as an item rated into nominal categories $\{0,1\}$ by two coders and compute Krippendorff's $\alpha$ on these binary decisions \cite{krippendorff2018content}. We report $\alpha$ separately for feature decisions and candidate role-framing decisions: $\alpha=0.74$ for features and $\alpha=0.84$ for candidate role framings. These reliability values describe the independent annotations prior to consensus selection of one primary role framing per thread.

\begin{table}[htbp]
\caption{Jaccard agreement for independently coded threads before consensus review.}
\label{tab:jaccard_summary}
\Description{The feature and candidate role samples contain 149 and 65 threads. Mean Jaccard similarity is 0.756 and 0.846, respectively.}
\centering
\begin{tabular}{@{}lrr@{}}
\toprule
Statistic & Features & Candidate roles \\
\midrule
Threads & 149 & 65 \\
Mean & 0.756 & 0.846 \\
First quartile & 0.500 & 0.500 \\
Median & 0.667 & 1.000 \\
Third quartile & 1.000 & 1.000 \\
Exact matches & 70 (47.0\%) & 45 (69.2\%) \\
\bottomrule
\end{tabular}
\end{table}

\section{Codebook for Feature Expectations and Role Framings}
\label{app:codebook}

Feature codes F1--F5 are multi-label. The subthemes below use the reporting labels in Table~\ref{tab:feature_expectations}; the indicators and boundary notes provide additional detail on the coding scope. Role codes R1--R6 describe candidate role framings used during independent coding; during joint review of all 208 threads, both coders agreed on one primary role framing according to the role that most centrally organizes the suggestion.

\subsection{Feature expectations}

\par\medskip\noindent\textbf{F1. Entertainment and Companionship}\par\nopagebreak\noindent Expectations that treat the companion as a partner for leisure, shared activities, and emotionally resonant interaction in everyday domestic life. \par\smallskip\noindent\textit{Indicators:} co-watching, co-playing, shared routines, affinity points, first impressions, affect persistence, proactive interaction, emotional responsiveness. 
\par\smallskip\noindent\textit{Subthemes:} F1a Joint Activities; F1b Quantitative Affinity Modeling; F1c Proactive, Human-like Interaction. \par\smallskip\noindent\textit{Boundary.} If the request is primarily about persona editing, identity lore, or long term relationship progression mechanics, also consider F2. If the request focuses on permissions, privacy, or safe escalation, also consider F4.

\par\medskip\noindent\textbf{F2. Customization}\par\nopagebreak\noindent Expectations focused on tailoring appearance, behavior, identity, and longitudinal development of the companion or \mbox{the relationship.} \par\smallskip\noindent\textit{Indicators:} avatar looks, outfits, voice style, personality settings, character canon, skill learning, character development. 
\par\smallskip\noindent\textit{Subthemes:} F2a Appearance and Behavioral Customization; F2b Growth-Oriented Capabilities. \par\smallskip\noindent\textit{Boundary.} If progression is explicitly framed through levels, points, rewards, or quests, also consider R3. If customization is framed as ownership or collectible display value, also consider R4.

\par\medskip\noindent\textbf{F3. Daily Assistance}\par\nopagebreak\noindent Expectations that position the companion as support for routine tasks, reminders, coaching, and day to \mbox{day management.} \par\smallskip\noindent\textit{Indicators:} wellbeing reminders, sleep monitoring, smart home control, lighting and music, alarms, notifications, calendars, planning, advice, status displays. 
\par\smallskip\noindent\textit{Subthemes:} F3a Health Monitoring; F3b Environment Control; F3c Daily Status Updates. \par\smallskip\noindent\textit{Boundary.} If the core request is cross device or multi unit continuity, also consider F5. If the thread frames the companion primarily as a utilitarian household helper, also consider R5 when role framing is explicit.

\par\medskip\noindent\textbf{F4. Control and Safety}\par\nopagebreak\noindent Expectations about boundary setting, permissions, privacy, security, and bystander aware behaviors in shared domestic settings. \par\smallskip\noindent\textit{Indicators:} owner and visitor recognition, family-friendly modes, limits on affection, content boundaries, privacy settings, camera or microphone governance, safe behavior around guests. 
\par\smallskip\noindent\textit{Subthemes:} F4a Context-Aware Safety; F4b Controllable Affection Levels; F4c Privacy Controls. \par\smallskip\noindent\textit{Boundary.} If romantic or sexually suggestive scripts are explicitly requested and the thread discusses gating or safety, code F4 and also consider R2 when the role framing is explicit.

\par\medskip\noindent\textbf{F5. Cross-Space and Social Connectivity}\par\nopagebreak\noindent Expectations about connectivity across multiple companion units, devices, households, and platforms, enabling continuity beyond a single device. \par\smallskip\noindent\textit{Indicators:} multi unit coordination, companion to companion interaction, cross household social linking, smart home integration, phone or car integration, cross platform continuity. 
\par\smallskip\noindent\textit{Subthemes:} F5a Companion-to-Companion Connectivity; F5b Companion-to-Device Connectivity. \par\smallskip\noindent\textit{Boundary.} If integration is mainly requested to enable daily tasks, code F5 together with F3 when both are central.

\subsection{Role framings}

\par\medskip\noindent\textbf{R1. Companion (Emotional support)}\par\nopagebreak\noindent The companion is framed as an emotionally supportive cohabiting presence in domestic life, with friend like or comfort oriented relationship scripts. \par\smallskip\noindent\textit{Indicators:} loneliness relief, comfort, bonding language, living with framing, companion having its own ongoing presence. \par\smallskip\noindent\textit{Boundary.} Use R1 when emotional support, friendship, or cohabiting companionship centrally organizes the thread. When practical household assistance is the primary framing, prefer R5.

\par\medskip\noindent\textbf{R2. Companion (Flirtatious partner)}\par\nopagebreak\noindent The companion is framed as a romantic or flirtatious partner, including intimacy oriented scripts and relationship dynamics. \par\smallskip\noindent\textit{Indicators:} romance, flirting, partner language, dating like interaction scripts, intimacy framing. \par\smallskip\noindent\textit{Boundary.} When the thread emphasizes content gating, consent, or behavior around guests, also code F4.

\par\medskip\noindent\textbf{R3. Gamified interaction}\par\nopagebreak\noindent The companion is framed through game mechanics, with progression loops such as points, levels, rewards, and character raising. \par\smallskip\noindent\textit{Indicators:} affinity points, leveling up, daily quests, rewards, progression systems, raising a character. \par\smallskip\noindent\textit{Boundary.} If progression is described as relationship growth without explicit game mechanics, code the relevant F2 growth feature and prefer R1 when companionship is the primary role framing.

\par\medskip\noindent\textbf{R4. Collectible figurine (Handheld or display companion)}\par\nopagebreak\noindent The companion is framed as an object to own, display, carry, or collect, emphasizing figurine like presence and collectible value. \par\smallskip\noindent\textit{Indicators:} collectible editions, desk display framing, ownership symbolism, limited edition language, display first orientation. \par\smallskip\noindent\textit{Boundary.} Cosmetic customization alone maps to F2a. Use R4 when collectible or ownership framing is explicit.

\par\medskip\noindent\textbf{R5. Functional and assistive roles}\par\nopagebreak\noindent The companion is framed as a functional household helper or task oriented appliance embedded in everyday routines. \par\smallskip\noindent\textit{Indicators:} assistant appliance language, productivity helper framing, smart home control as a role, utilitarian domestic \mbox{helper scripts.} \par\smallskip\noindent\textit{Boundary.} Use R5 when practical household assistance centrally organizes the thread. Assistant capabilities mentioned only as supporting features remain F3 unless the overall thread positions the companion primarily as a functional helper.

\par\medskip\noindent\textbf{R6. Self projection and digital identity extension}\par\nopagebreak\noindent The companion is framed as an avatar, proxy, or extension of a person for identity performance, representation, or acting on that person's behalf. \par\smallskip\noindent\textit{Indicators:} avatar language, digital self framing, proxy presence, identity extension across contexts, representing a person through the companion. \par\smallskip\noindent\textit{Boundary.} If the thread is about platform linking or connectivity without identity framing, prefer F5 rather than R6.

\section{Supplementary Topic Sensitivity Analysis}
\label{app:topic_sensitivity}

\subsection*{BERTopic configuration and interpretation}
\label{app:bertopic_config}
We conducted topic modeling on the collected suggestion posts to identify broad expectations and concerns regarding domestic volumetric AI companions. Because individual posts were the units of topic modeling, the resulting topic proportions reflect the distribution of messages across topics. Threads that generated more replies contributed more observations to this analysis. We therefore use these proportions to characterize the distribution of discussion activity within the corpus. First, the raw texts were preprocessed using a customized pipeline: HTML tags, non ASCII characters, emojis, URLs and punctuation were removed; whitespace was normalized; fancy quotes were replaced; and stopwords were filtered out.

Each text segment was then encoded into a 768 dimensional semantic vector using the SentenceTransformer model \texttt{all-mpnet-base-v2} \cite{reimers2019sentence, song2020mpnet}. We applied UMAP \cite{mcinnes2018umap} with a fixed random seed of 42. After dimensionality reduction, we used the elbow method to identify the optimal number of clusters, balancing topic granularity with interpretability (see Fig.~\ref{fig:elbow}). In our study, using around 20 clusters provided an effective balance for the analysis.

For clustering, we employed KMeans \cite{lloyd1982kmeans} (with the number of clusters determined via the elbow method), configured with $n\_init=20$, $max\_iter=500$, and $random\_state=42$. This approach was integrated into the BERTopic framework\cite{grootendorst2022bertopic}. Representative keywords for each cluster were extracted using a c-TF-IDF transformer and a representation model inspired by KeyBERT \cite{grootendorst2020keybert} (with $nr\_repr\_docs=8$).

The resulting topic representations were exported for further qualitative analysis, including topic hierarchies and cluster visualizations. The topics were generated entirely through unsupervised topic modeling. We used UMAP to obtain a low dimensional representation for clustering ($n\_neighbors=200$, $n\_components=5$, $min\_dist=0.0$, $metric=\texttt{cosine}$). For visualization, we fit with n\_components=2 and projected into a 2D space. Based on these keyword clusters, we performed a lightweight topic audit and labeling process. We grouped and refined the cluster terms to assign interpretable labels to each topic. This step produced a corpus level topic map that we used as an index to support navigation and coverage checking during the subsequent close reading \mbox{of threads.}

The cluster selection, interpretation of the UMAP projection, and post- and thread-level findings are reported in Section~\ref{sec:discussion_landscape}. The supplementary lexical analyses below examine the stability and coverage of recurring discussion areas.

\subsection*{Supplementary lexical analysis}
To examine whether the broad discussion areas were sensitive to alternative computational choices, we conducted a supplementary lexical analysis of the same corpus. This analysis used TF--IDF representations of unigrams and bigrams (minimum document frequency of two, standard English stopwords removed, sublinear term frequency), followed by truncated singular value decomposition (50 dimensions) and $L_2$ normalization. After removal of URLs, markup, non-ASCII characters, and punctuation, 189 messages contained no terms in the resulting vocabulary; the remaining 4,192 messages were included in this supplementary analysis. We fitted KMeans with $k\in\{15,20,25\}$, ten initializations per run, a maximum of 500 iterations, and three random seeds (42, 43, and 44). The original BERTopic results in Sec.~4.1 were retained.

For each run, we calculated mean topic coherence using normalized pointwise mutual information (NPMI) over pairs of the ten highest-ranked unigram terms per cluster, with terms ranked by mean within-cluster unigram TF--IDF and co-occurrence measured across documents. Unobserved word pairs were assigned an NPMI of $-1$. We also calculated cosine silhouette scores on a fixed random sample of 2,500 documents, and evaluated agreement across the three seeds at each $k$ using the adjusted Rand \mbox{index (ARI).} Table~\ref{tab:topic_sensitivity} summarizes these results.

\begin{table}[htbp]
\centering
\small
\caption{Supplementary lexical sensitivity analysis. NPMI and silhouette values are means and sample standard deviations across three seeds. ARI is the mean across the three pairwise comparisons between seeds at each $k$.}
\label{tab:topic_sensitivity}
\Description{A table comparing NPMI, silhouette scores, and adjusted Rand indices for 15, 20, and 25 clusters in a supplementary lexical analysis.}
\setlength{\tabcolsep}{3pt}\begin{tabular}{@{}lccc@{}}
\toprule
Clusters ($k$) & NPMI & Silhouette & ARI \\
\midrule
15 & $0.024\pm0.008$ & $0.147\pm0.005$ & 0.468 \\
20 & $-0.015\pm0.015$ & $0.175\pm0.002$ & 0.567 \\
25 & $-0.050\pm0.021$ & $0.199\pm0.006$ & 0.524 \\
\bottomrule
\end{tabular}
\end{table}

In the seed-42 solutions, clusters concerning device memory and cost (e.g., RAM, 8GB, 16GB, board, and cost), character model customization (e.g., 3D, FBX, outfit, and model), and character presence in physical spaces (e.g., room, space, and Codie) appeared at all three cluster counts. The cluster assignments nevertheless varied across configurations (ARI of 0.493 between 15 and 20 clusters, and 0.542 between 20 and 25 clusters, using seed 42). The 20-cluster lexical solution had the highest average agreement across seeds, while the silhouette score increased with $k$ and mean lexical coherence declined. These results suggest that several broad discussion areas recur under an alternative representation, while finer partitions and their exact proportions remain sensitive to analytical choices. The lexical analysis is complementary to the original embedding-based analysis and does not provide a direct measure of the coherence or stability of the original BERTopic assignments.

\subsection{Recurrence of broad discussion areas}
\label{app:topic_recurrence}
To examine thematic recurrence across all nine supplementary runs, we used four sets of anchor terms drawn from the discussion areas identified in the initial inspection of the lexical solutions. For each area and run, we checked whether at least three of its anchor terms occurred among the ten highest-ranked unigram terms of a single cluster. Table~\ref{tab:topic_recurrence} summarizes this descriptive, post hoc comparison. All four areas were recovered in each of the nine runs. The comparison concerns the recurrence of broad discussion areas; it does not require identical cluster memberships or one-to-one correspondence with the original BERTopic topics.

\begin{table}[htbp]
\centering
\small
\caption{Recurrence of four discussion areas across the supplementary lexical configurations. Columns show $k=15,20,25$. Each cell reports the number of seeds (out of three) for which a cluster contained at least three of the listed anchor terms among its ten highest-ranked unigrams.}
\label{tab:topic_recurrence}
\Description{A table showing that four broad discussion areas were identified by the anchor-term criterion for all three random seeds at each of 15, 20, and 25 clusters.}
\setlength{\tabcolsep}{2pt}\begin{tabular}{@{}P{.29\linewidth}P{.39\linewidth}ccc@{}}
\toprule
Area & Anchor terms & 15 & 20 & 25 \\
\midrule
Hardware configuration & ram, cost, 8gb, 16gb, board & 3/3 & 3/3 & 3/3 \\
Character customization & model, 3d, fbx, outfit, rigged & 3/3 & 3/3 & 3/3 \\
Physical spaces & room, space, spaces, desk, codie & 3/3 & 3/3 & 3/3 \\
Device integration & ai, llm, app, phone, device, home, sdk & 3/3 & 3/3 & 3/3 \\
\bottomrule
\end{tabular}
\end{table}

\begin{table*}[t]
\caption{Post shares and thread coverage by lexical cluster ($k=20$, seed 42). Posts use 4,192 retained messages. Coverage uses 430 threads. Equal shares weight each thread equally. The final columns report counts and percentages within Code27 (245 threads) and DiPal (185 threads).}
\label{tab:thread_coverage}
\Description{Twenty clusters with their four leading terms, post shares, thread counts, coverage, equal-thread shares and coverage within each community. The RAM cluster appears in 3 Code27 and 17 DiPal threads.}
\centering
\small\renewcommand{\arraystretch}{1.2}
\setlength{\tabcolsep}{3pt}
\begin{tabular*}{\linewidth}{@{\extracolsep{\fill}}rlrrrrrr@{}}
\toprule
ID & Leading terms & Posts (\%) & Threads & Cov. (\%) & Equal (\%) & Code27 & DiPal \\
\midrule
0 & models, anime, aplaybox, saw & 3.5 & 53 & 12.3 & 2.6 & 20 (8.2\%) & 33 (17.8\%) \\
1 & use, dipal, ai, llm & 8.5 & 148 & 34.4 & 8.8 & 66 (26.9\%) & 82 (44.3\%) \\
2 & think, don, like, dont & 4.1 & 99 & 23.0 & 4.8 & 50 (20.4\%) & 49 (26.5\%) \\
3 & character, able, characters, app & 6.8 & 158 & 36.7 & 10.1 & 85 (34.7\%) & 73 (39.5\%) \\
4 & yes, dipal, ks, said & 2.4 & 66 & 15.3 & 2.2 & 35 (14.3\%) & 31 (16.8\%) \\
5 & know, don, like, just & 3.7 & 89 & 20.7 & 3.7 & 38 (15.5\%) & 51 (27.6\%) \\
6 & just, like, thinking, idea & 4.8 & 101 & 23.5 & 4.0 & 45 (18.4\%) & 56 (30.3\%) \\
7 & people, help, suggestion, support & 6.0 & 120 & 27.9 & 6.8 & 54 (22.0\%) & 66 (35.7\%) \\
8 & ram, pay, cost, dipal & 4.1 & 20 & 4.7 & 0.6 & 3 (1.2\%) & 17 (9.2\%) \\
9 & model, 3d, fbx, outfit & 3.3 & 54 & 12.6 & 2.1 & 23 (9.4\%) & 31 (16.8\%) \\
10 & kickstarter, number, backers, going & 6.9 & 100 & 23.3 & 4.6 & 48 (19.6\%) & 52 (28.1\%) \\
11 & want, just, dont, don & 3.5 & 67 & 15.6 & 2.7 & 35 (14.3\%) & 32 (17.3\%) \\
12 & codie, like, space, room & 4.3 & 106 & 24.7 & 8.5 & 101 (41.2\%) & 5 (2.7\%) \\
13 & oh, okay, bump, yeah & 1.6 & 41 & 9.5 & 0.9 & 18 (7.3\%) & 23 (12.4\%) \\
14 & make, happen, like, ai & 3.2 & 76 & 17.7 & 3.3 & 34 (13.9\%) & 42 (22.7\%) \\
15 & time, check, things, long & 3.8 & 79 & 18.4 & 3.4 & 34 (13.9\%) & 45 (24.3\%) \\
16 & lol, idea, good, yeah & 17.6 & 239 & 55.6 & 15.9 & 113 (46.1\%) & 126 (68.1\%) \\
17 & like, idea, animations, feel & 5.6 & 134 & 31.2 & 6.9 & 66 (26.9\%) & 68 (36.8\%) \\
18 & sure, possible, make, im & 2.6 & 72 & 16.7 & 2.8 & 39 (15.9\%) & 33 (17.8\%) \\
19 & maybe, pretty, like, base & 3.6 & 104 & 24.2 & 5.2 & 55 (22.4\%) & 49 (26.5\%) \\
\bottomrule
\end{tabular*}
\end{table*}

\subsection{Thread-level coverage in the supplementary lexical model}
\label{app:thread_coverage}
We retained the association between every message and its suggestion thread, identifying threads by the combination of community and thread title. For the supplementary lexical solutions at $k=20$, all 430 threads contained at least one of the 4,192 messages with nonempty vocabulary representations. Let $n_{tc}$ denote the number of retained messages from thread $t$ assigned to lexical cluster $c$, and let $n_t$ denote the number of retained messages from thread $t$. We calculated three complementary summaries: the message-level share $\sum_t n_{tc}/\sum_t n_t$, the thread coverage $\sum_t \mathbf{1}[n_{tc}>0]/430$, and the equal-thread-weighted share $\frac{1}{430}\sum_t n_{tc}/n_t$. Coverage is non-exclusive because a thread may contain messages assigned to multiple clusters; equal-thread-weighted shares sum to one.

Table~\ref{tab:thread_coverage} reports all 20 clusters from the seed-42 solution, with the leading four terms serving as identifiers. Across all threads, 361 of 430 (84.0\%) contained messages from at least two lexical clusters, and the median number of clusters represented per thread was three. The RAM and cost cluster was particularly concentrated: across seeds 42, 43, and 44, corresponding clusters identified by the recurring RAM and cost keywords appeared in 17--20 threads and accounted for 3.7--4.1\% of retained posts, but only 0.4--0.6\% under equal thread weighting. The clusters identified by room and space terms occurred in 106--110 threads, accounting for 4.3--4.6\% of retained posts and 7.9--8.7\% under equal thread weighting. The model and outfit clusters occurred in 54--55 threads, representing 3.3\% of retained posts and 2.1--2.2\% under equal thread weighting. This analysis illustrates the distinction between the intensity of discussion and its distribution across suggestion threads. The lexical cluster IDs and frequencies are independent of the original BERTopic display IDs and frequencies in Table~\ref{tab:topics}.

\ifdim\dimexpr\pagegoal-\pagetotal\relax<17\baselineskip
  \newpage
\fi
\subsection{Cross-community thread coverage}
\label{app:community_coverage}
We calculated thread coverage separately for the two product communities in the supplementary lexical solution ($k=20$, seed 42). For each cluster, coverage is the proportion of threads within a community that contain at least one message assigned to that cluster. The denominators are 245 Code27 threads and 185 DiPal threads. Coverage is non-exclusive. Table~\ref{tab:thread_coverage} reports the distributions for all 20 supplementary clusters. The character and app cluster and the AI and LLM cluster occur in both communities, while discussion of RAM and cost is more concentrated in DiPal. Product-specific vocabulary and development events can influence lexical clustering, so these distributions characterize discussion coverage within the two communities.

\end{document}